\documentclass{relaxed_system_lab}

\usepackage[T1]{fontenc}
\usepackage[utf8]{inputenc}
\usepackage{amsmath,amssymb,amsthm,mathtools}
\usepackage{thmtools,thm-restate}
\usepackage{enumitem}
\usepackage{float}
\usepackage{wrapfig}
\usepackage{algorithm}
\usepackage[noend]{algpseudocode}

\makeatletter
\providecommand{\theHALG@line}{\theALG@line}
\renewcommand{\theHALG@line}{\thealgorithm.\arabic{ALG@line}}
\@ifundefined{newcounteralias}{}{%
  \renewcommand\thmt@autorefsetup{\@xa\def\csname\thmt@envname autorefname\@xa\endcsname\@xa{\thmt@thmname}}%
}
\makeatother

\newtheorem{theorem}{Theorem}[section]
\newtheorem{lemma}[theorem]{Lemma}
\newtheorem{corollary}[theorem]{Corollary}

\theoremstyle{definition}
\newtheorem{definition}[theorem]{Definition}

\newcommand{\Restate}[2]{%
  \begingroup
  \expandafter\let\expandafter\originalstatement\csname #1\endcsname
  \expandafter\def\csname #1\endcsname{\originalstatement[Restated]}%
  #2*%
  \endgroup
}

\newcommand{\AC}{\mathsf{AC}}

\newcommand{\Pair}{\operatorname{Pair}}
\newcommand{\Word}{\operatorname{Word}}
\newcommand{\Path}{\operatorname{Path}}
\newcommand{\Unif}{\operatorname{Unif}}
\newcommand{\TV}{\mathrm{TV}}
\newcommand{\bits}{\{0,1\}}
\newcommand{\mask}{\mathtt{M}}
\newcommand{\ind}{\mathbf{1}}
\newcommand{\poly}{\operatorname{poly}}

\newcommand{\Aref}[1]{Algorithm~\ref{#1}}

\title{Revision Provably Reduces Sequential Computation in Diffusion Language Models}

\author[1,2,*,\dagger]{Jiarui Zhang}
\author[1,*]{Chengwei Liang}
\author[3]{Haozhe Jiang}
\author[2]{Binhang Yuan}
\author[1]{Jingzhao Zhang}

\affiliation[1]{Institute for Interdisciplinary Information Sciences, Tsinghua University}
\addtolist[2]{HKUST}{\affiliationlist}{\affiliationformat}{\\}
\affiliation[3]{University of California, Berkeley}

\abstract{%
Diffusion language models (DLMs) generate multiple tokens with a
single forward pass per decoding round, achieving greater parallelism
than autoregressive models (ARMs).
Revision promises further reductions in sequential computation by allowing a DLM to overwrite previously
generated tokens and thereby reducing the number of decoding rounds. Yet it
remains unclear whether this advantage persists as DLMs evolve. To assess the
expressive power of DLMs with and without revision, we work in a model where each Transformer's decoding
round uses $\AC^0$ computation.
We compare the minimum number of rounds each class needs
to sample $(X,f_L(X))$, where the word $X$ is
uniform on $\bits^n$ and $f_L$ is the membership function of a binary regular
language $L$. We show that revision yields an asymptotic advantage. A DLM with
revision exactly samples this distribution in at most two rounds without
chain-of-thought (CoT) positions. However, a DLM without revision
has tight round complexity $\Theta(\log n/\log\log n)$ even with a constant
number of CoT positions for every $L\notin\AC^0$, i.e., every regular
language whose membership cannot be computed by such circuits.
Moreover, for every such $L$ and every constant $\theta>0$,
$O(n^{1-\theta})$ CoT positions do not suffice to sample this distribution
in constant rounds without revision. We further show that there is a
separation when the goal is to approximately sample a length-$n$ word uniformly from some
regular language $L$. These results provide a theoretical framework for understanding how revision reduces
sequential computation and expands the scope of parallel speedups achievable by DLMs.
}

\begin{document}
\maketitle
\begingroup
\renewcommand{\thefootnote}{\fnsymbol{footnote}}
\footnotetext[1]{Equal contribution.}
\footnotetext[2]{Work done at HKUST. Personal email: \url{jiarui-z23@mails.tsinghua.edu.cn}.}
\endgroup

\section{Introduction}

% Suggestion for a better flow for Intro:
% \begin{itemize}
%     \item Start from saying that DLMs emerge as a strong alternative to ARM due to the promise of fast generation. Cite more empirical works such as llada, mercury, and diffusiongemma.
%     \item Architecture designs have been changing fast. It is not clear which components would retain and which design choices would transfer to meaningful capability gain.
%     \item This situation makes theory and expressivity research particularly relevant because it could clarify the limits of the architectural designs.
%     \item Discuss the recent surge of interest in revision. The recent interest in DLM started from pure MDM (like llada), to mixing some revision data (like seed-diffusion) or post-training a revision module (like ReMDM), to fully revision-based pretraining (such as diffusiongemma).
%     \item Now we can raise the theoretical problem to be studied, and why we study this particular problem.
%     \item We need to define round complexity, at least informally in intro, because it is the central quantity and is not completely clear, especially when talking about arm and cot.
%     \item The rest of the Intro could be kept as what it is for now.
% \end{itemize}

Diffusion language models (DLMs) have recently emerged as a promising
alternative to autoregressive models (ARMs) because they allow much greater
parallelism during generation
\citep{nie2025large,labs2025mercuryultrafastlanguagemodels,diffusiongemmateam2026diffusiongemmatechnicalreport}.
By decoding multiple masked positions simultaneously, DLMs reduce the
sequential computation needed to produce a sequence.

This capability has driven rapid progress in DLM development. As DLMs evolve,
it is unclear which design choices will continue to be effective. This
uncertainty makes theoretical research on expressivity particularly relevant because it
can examine what each design could achieve with every other aspect of the DLM
optimized within that design, thereby clarifying its limits.

Revision is one such design choice, with recent studies reporting improvements in generation quality and decoding parallelism
\citep{song2025seed,bie2026llada2,wang2026generalized}.
It allows a DLM to overwrite previously revealed tokens. This can enable more
aggressive parallel decoding without making early predictions irrevocable,
thereby reducing sequential computation. In this work,
we compare the limits of DLMs with and without revision, examining whether revision can still
reduce sequential computation even when models are optimized within their
respective design classes.

To make this precise, we measure the minimum number of decoding rounds
required to sample a target distribution at a given sequence length for each
DLM class (with or without revision).  A DLM starts with a sequence of
mask tokens. In each round, a DLM without revision selects a subset of masked
positions to decode in parallel.
With revision, it can also select positions decoded in earlier rounds.  A DLM may
also use chain-of-thought (CoT) positions as extra workspace, storing tokens
that can guide later rounds but are not part of the output.  We use
$\AC^0$ computation per round (polynomial-size, constant-depth circuits with
unbounded-fan-in AND and NOT gates) and $O(\log n)$ fair bits per token draw,
and connect this circuit model to Transformer realizations in
\cref{sec:transformer-realization}.

To study
asymptotic behavior, we consider a family of target distributions
indexed by $n$ and use round complexity to describe how the minimum number of
rounds for exact sampling grows with $n$. \citet{jiang2026dlm} provide an initial result that separates the two model classes.
They consider the input--output pair
distribution for parity on $n$ input bits, that is, the distribution of
\[
  (X_1,\ldots,X_n,\text{parity}(X_1,\ldots,X_n)),
\]
where $X_1,\ldots,X_n$ are
independent
fair bits.  With no CoT positions, a DLM without revision
cannot sample this distribution in any constant number of rounds, while a
DLM with revision samples it in two rounds.
This establishes a round-complexity gap between DLMs with and without revision.

This separation motivates a broader investigation into which functions yield
such a gap and how large it can be.
We consider the membership functions
$f_L(x)\coloneqq\mathbf{1}[x\in L]$ of binary regular languages
$L\subseteq\{0,1\}^*$, including parity.
We study sampling from the input--output pair distribution
\citep{viola2012complexity,de2012extractors,viola2020sampling}
\begin{equation}
  \Pair_{L,n}
  \coloneqq
  \operatorname{Law}\bigl(X,f_L(X)\bigr),
  \qquad
  X\sim\Unif(\{0,1\}^{n}),
  \label{eq:pair}
\end{equation}
where $\Unif(\cdot)$ denotes the uniform distribution.  We prove that the round-complexity gap extends to every binary regular
language outside $\AC^0$.
Our first result (\Cref{thm:revision-upper}) shows that a DLM with revision
exactly samples $\Pair_{L,n}$ in at most two rounds with no CoT positions, lifting the parity result
of \citet{jiang2026dlm} to the entire class of binary regular languages.

For DLMs without revision, the round complexity depends on the
circuit complexity of the language $L$ (\Cref{cor:tight-round-characterization}).  If $L\in\AC^0$,
i.e., if $f_L$ is computable in $\AC^0$, two rounds
still suffice, so revision provides no
% round-complexity
advantage. If
$L\notin\AC^0$, the tight round complexity is
$\Theta(\log n/\log\log n)$ with a constant CoT budget, which gives rise to the
separation between the two models.

\begin{table}[t]
  \caption{Round complexity for regular-language sampling with a constant CoT budget.}
  \label{tab:intro-separation}
  \centering
  \begin{tabular}{ccccc}
    \toprule
    \multirow{2}{*}{Distribution} & \multirow{2}{*}{Language class} &
      DLM w/ & DLM w/o & \multirow{2}{*}{Reference} \\
      & & revision & revision & \\
    \midrule
    \multirow{3.5}{*}{$\Pair_{L,n}$} & $L=\mathsf{PARITY}$ & $=2$ & $\omega(1)^{*}$ & \citet{jiang2026dlm} \\
    \cmidrule(lr){2-5}
      & $L\in\AC^0$ & $\leq 2$ & $\leq 2$ & \multirow{2}{*}{Ours} \\
      & $L\notin\AC^0$ & $\leq 2$ &
      $\Theta(\log n/\log\log n)$ & \\
    \midrule
    \multirow{2}{*}{$\Word_{L,n}$} & $L=0^*1^*$ & $\leq 2$ & $\Omega(\log n)$ & \multirow{2}{*}{Ours} \\
      & all regular $L$ & $\leq 2$ & --- & \\
    \bottomrule
    \multicolumn{5}{l}{\footnotesize $^{*}$\,This lower bound assumes no CoT positions.} \\
  \end{tabular}
\end{table}

We further show that this gap cannot be eliminated unless a DLM without revision uses a near-linear CoT budget to compensate for its inability to overwrite tokens (\Cref{thm:essential-linear-cot}).
Specifically, for every constant $\theta>0$, $O(n^{1-\theta})$ CoT
positions are insufficient for constant-round sampling by a DLM without revision,
and the lower
bound is essentially tight because $n$ positions suffice.

In addition to the joint distribution $\Pair_{L,n}$, a regular language $L$
induces the conditional distribution of $X$ given $f_L(X)=1$
\citep{goldwurm2001circuit,bernardi2012linear,oudinet2013dichotomic},
\begin{equation*}
  \Word_{L,n}\coloneqq\Unif(L\cap\bits^n),
  \qquad\text{for }L\cap\bits^n\ne\varnothing.
\end{equation*}
We show that
revision can yield a round-complexity gap for
$\Word_{L,n}$ as well.  Since its atoms need not have dyadic probabilities
(of the form $a/2^b$ for integers $a,b\geq 0$), we study approximate
sampling in total variation (TV) distance.
For every fixed $\epsilon>0$, there is a DLM with revision that
approximates $\Word_{L,n}$ to within $\epsilon$ in two rounds using a constant
number of CoT positions.  In contrast, under the same CoT constraint, a DLM
without revision requires $\Omega_\epsilon(\log n)$ rounds for $L=0^*1^*$.

Together, these results characterize the round-complexity gap for
$\Pair_{L,n}$ and show that a gap can also arise for $\Word_{L,n}$,
as summarized in \Cref{tab:intro-separation}.
Thus, even when models are optimized within their respective design classes,
revision can yield an asymptotic improvement in round complexity rather than merely a
constant-factor gain.

More broadly, our techniques establish significant results on constant-depth
sampling for distributions induced by regular languages, including the input--output
pair distribution $\Pair_{L,n}$ and the conditional distribution
$\Unif(L\cap\bits^n)$, and for acceptance-conditioned and unconditioned
trajectories of finite Markov chains.  
These results form a second main contribution of this work.  See
\Cref{app:ac0-sampling-results} for details.

\section{Preliminaries}
\label{sec:preliminaries}

This section formalizes exact sampling by DLMs, defines the round and CoT
complexities used in our results, and reviews notation for regular languages.

\subsection{DLM sampling model}
\label{sec:dlm-model}

\paragraph{DLM decoding process.}
Let the token vocabulary be $V=\bits$ and let $\mask$ denote a mask token.  A \textbf{DLM} is specified by
$(N,D,\rho,F,p)$, where $N$ is the sequence length, $D$ is the number of
decoding rounds, $\rho\in\{\circlearrowleft,\times\}$ specifies whether
revision is allowed, $F$ is the unmasking policy, and $p$ is the predictor.
The decoding process (\Aref{alg:dlm-decoding}) starts from a sequence of $N$
mask tokens and runs for $D$ rounds.  In each round, given the current
sequence $z$, the deterministic policy $F$ selects a set of positions, and
the predictor $p$ independently draws a fresh token at each selected position
$i$ from its marginal distribution $p^{(i)}(\cdot\mid z)$ over $V$.  After
$D$ rounds, every position must contain a token from $V$.  With a CoT
budget $k$, the $N$ positions are partitioned into a CoT set $\mathcal C$ of size $k$ and
an output set $\mathcal O$ of size $N-k$.  Both the policy $F$ and predictor
$p$ read the full sequence, but only the output subsequence $z_{\mathcal O}$,
in position order, is returned.

\begin{algorithm}[ht]
\caption{DLM decoding}
\label{alg:dlm-decoding}
\begin{algorithmic}[1]
\State \textbf{Input:} CoT budget $k$, with $[N]=\mathcal C\sqcup\mathcal O$ and $|\mathcal C|=k$
\State $z\gets \mask^N$
\For{$t=1,\ldots,D$}
  \State $S\gets F(z)$
  \ForAll{$i\in S$ \textbf{in parallel}}
    \State sample $z_i\sim p^{(i)}(\cdot\mid z)$ over $V$
  \EndFor
\EndFor
\State \Return $z_{\mathcal O}$ \Comment{discard the CoT subsequence $z_{\mathcal C}$}
\end{algorithmic}
\end{algorithm}

In a \textbf{DLM without revision} ($\rho=\times$), the policy may select
only masked positions, so $F(z)\subseteq\{i:z_i=\mask\}$.  Once a token is
revealed, it is never updated.  In a \textbf{DLM with revision}
($\rho=\circlearrowleft$), the policy may select any position, so
$F(z)\subseteq[N]$.
% A revealed token may be overwritten with a fresh sample
% from its local predictor, but it never becomes masked again.
The formulation above aligns with common decoding processes for DLMs with and without
revision \citep{nie2025large,song2025seed,li2025survey}.

\paragraph{DLM circuit model.}
An \textbf{$\AC^0$ circuit family} consists of Boolean circuits with unbounded-fan-in
AND gates and NOT gates.  The family has a common polynomial size
bound in the number of input bits and a common constant depth bound.
Depth is the maximum number of gates on an input-to-output path, including
NOT gates.  A \textbf{randomized-$\AC^0$ circuit family} is an $\AC^0$ circuit family whose circuits
additionally take polynomially many independent fair bits.  Consider such a
circuit $R$ with ordinary input $x$, $r$ fair bits, and finite output alphabet
$\Omega$.  On input $x$, the circuit $R$
\textbf{exactly samples} a distribution $\mathcal D$ on $\Omega$
if, for every $z\in\Omega$,
\begin{equation}
  \Pr_{U\sim\Unif(\bits^r)}[R(x,U)=z]
  =
  \Pr_{Z\sim\mathcal D}[Z=z].
  \label{eq:exact-sampling}
\end{equation}

We study \textbf{families of DLMs} $(S_n)_{n\geq1}$, where
$S_n=(N_n,D_n,\rho,F_n,p_n)$ and the revision status $\rho$ is the same
for all $n$.  The policies $(F_n)_{n\geq1}$ are computed by an
$\AC^0$ circuit family, while the predictor marginals
$(p_n^{(i)})_{n\geq1,\,i\in[N_n]}$ are sampled by a randomized-$\AC^0$ circuit family.
We additionally assume that each predictor marginal uses $O(\log n)$
independent fair bits.
Both circuit families take the current sequence $z$ of length $N_n$ as their
ordinary input, and the randomized family samples from each conditional
distribution $p_n^{(i)}(\cdot\mid z)$ exactly.  We omit the subscript $n$ when
the length is clear.

\emph{Remark.} The following points explain why our circuit model is a
reasonable choice and clarify how to interpret the separations obtained
within it.  First, an unrestricted round could hide arbitrarily complex
computation rather than represent a bounded model forward pass.  Second, the
per-round $\AC^0$ restriction matches the logit expressivity of the
constant-depth, constant-precision, polynomial-width Transformers considered
below (\Cref{lem:transformer-logits}).  Third, we aim to use the separation
established in the $\AC^0$ model to offer a theoretical indication that
revision can extend the limits of parallel sampling by DLMs more broadly.
Finally, for approximate
uniform sampling from $L=0^*1^*$, the no-revision
lower bound holds even with computationally unrestricted policies
and predictors, provided the CoT budget is constant
(\Cref{thm:change-point-lower}).

\paragraph{Transformer realization.}
\label{sec:transformer-realization}
To connect
the circuit model to a neural implementation, we consider constant-depth,
constant-precision, polynomial-width Transformers \citep{li2024cot}.
DLMs use full attention, and ARMs use
causal attention.  We say that a model family is \textbf{Transformer-realized} if its
policies and predictors are implemented by this architecture,
with token sampling and unmasking as in \Aref{alg:transformer-sampling} and
\Aref{alg:transformer-unmasking}.

\begin{restatable}{theorem}{transformerrealizationtheorem}
\label{thm:transformer-realization}
All round and CoT upper and lower bounds in
\Cref{sec:revision,sec:limits-no-revision,sec:approximate-sampling} remain
valid for Transformer-realized families under their stated assumptions.
\end{restatable}

The lower bounds apply because Transformer-realized families satisfy the
circuit-model restrictions.  The upper bounds follow because the logits
implementing our constructions' policies and predictors are
$\AC^0$-computable.  The proof is given in \Cref{app:transformer-realization}.

\paragraph{DLM sampling task.}
Let $\mathcal D=(\mathcal D_n)_{n\in I}$ be a distribution family with index set
$I\subseteq\mathbb N_{\geq1}$, where $\mathcal D_n$ is a distribution on
$\bits^{\ell_n}$.  For an error tolerance $\epsilon\geq0$, a DLM family $S=(S_n)_{n\geq1}$
\textbf{$\epsilon$-approximately samples $\mathcal D$ with CoT budget}
$(k_n)_{n\geq1}$ if, for every $n\in I$, the model $S_n$ has $N_n=\ell_n+k_n$
positions partitioned into an output set $\mathcal O_n$ of size $\ell_n$ and a CoT
set $\mathcal C_n$ of size $k_n$, and the marginal law $Q_n$ of the output
subsequence $z_{\mathcal O_n}$
is within total variation distance $\epsilon$ of $\mathcal D_n$, i.e.,
\begin{equation*}
  d_{\TV}(Q_n,\mathcal D_n)
  =\frac12\sum_{x\in\bits^{\ell_n}}|Q_n(x)-\mathcal D_n(x)|
  \leq\epsilon.
\end{equation*}
In particular, when
$\epsilon=0$, we say that the DLM family $S$ \textbf{samples $\mathcal D$ with CoT budget}
$(k_n)_{n\geq1}$, or \textbf{samples $\mathcal D$ without CoT} if $k_n=0$
for all $n$.

For a language $L$, write the distribution families as
$\Pair_L=(\Pair_{L,n})_{n\geq1}$ and
$\Word_L=(\Word_{L,n})_{n\in\{n\geq1:L\cap\bits^n\ne\varnothing\}}$.

\subsection{Round and CoT complexity}
\label{sec:resource-complexity}

For a DLM family $S=(S_n)_{n\geq1}$, define its
\textbf{(worst-length) round complexity} by
$R_S(n)\coloneqq\max_{1\leq m\leq n}D_m$.
If $S$ has CoT budget $(k_n)_{n\geq1}$, define its
\textbf{(worst-length) CoT complexity} by
$K_S(n)\coloneqq\max_{1\leq m\leq n}k_m$.

\emph{Remark.} Rather than measuring complexity at length $n$ by $D_n$ alone,
we use the prefix maximum $R_S(n)$ for three reasons.  First, for
% an eventually
a
positive, nondecreasing function $T(n)$,
$D_n\in O(T(n))$ is equivalent to $R_S(n)\in O(T(n))$.  Second, a
pointwise lower bound $D_n\in\Omega(T(n))$ need not
hold
% for a regular-language target
because some
lengths may admit $O(1)$-round samplers while others require $\Omega(T(n))$ rounds.
Third, a weaker statement $D_n\notin o(T(n))$ does not capture this
worst-length behavior.  In contrast, $R_S(n)\in\Omega(T(n))$ is strictly
stronger because it guarantees that lengths requiring $\Omega(T(n))$ rounds
occur densely.  The same three reasons apply to CoT
complexity.

Finally, we define the \textbf{round complexity of a distribution family}
$\mathcal D$.
For an error tolerance $\epsilon\geq0$ and revision status
$\rho\in\{\circlearrowleft,\times\}$, let
$\mathcal S_\epsilon^\rho(\mathcal D)$ denote the set of DLM families
with revision status $\rho$ that
$\epsilon$-approximately sample $\mathcal D$ with a constant CoT budget,
i.e., $\sup_n k_n<\infty$.  For a positive, nondecreasing
function $T$, we write
\begin{align*}
  R_\epsilon^\rho(\mathcal D)\in O(T(n))
  &\quad\Longleftrightarrow\quad
  \exists S\in\mathcal S_\epsilon^\rho(\mathcal D),\quad R_S(n)\in O(T(n)),\\
  R_\epsilon^\rho(\mathcal D)\in \Omega(T(n))
  &\quad\Longleftrightarrow\quad
  \forall S\in\mathcal S_\epsilon^\rho(\mathcal D),\quad R_S(n)\in \Omega(T(n)).
\end{align*}
We write $R_\epsilon^\rho(\mathcal D)\in\Theta(T(n))$ when both the upper
and lower bounds above hold.
In particular, $R^\rho(\mathcal D)\coloneqq R_0^\rho(\mathcal D)$
denotes exact-sampling round complexity.

\subsection{Regular languages and DFA runs}
\label{sec:finite-state-prelim}

A binary language $L\subseteq\bits^*$ is \textbf{regular} if it is recognized by a
\textbf{deterministic finite automaton (DFA)} \citep{rabin1959finite}.  A DFA
$\mathcal A=(Q,\Sigma,\delta,q_0,F)$ over a finite alphabet $\Sigma$ has a
finite state set $Q$, transition function $\delta:Q\times\Sigma\to Q$,
start state $q_0\in Q$, and accepting-state set $F\subseteq Q$.
Extend the transition function $\delta$ to words $w\in\Sigma^*$ by
$\delta^*(q,\varepsilon)\coloneqq q$ for the empty word $\varepsilon$ and
$\delta^*(q,wa)\coloneqq\delta(\delta^*(q,w),a)$ for $a\in\Sigma$, so that
$\delta^*(q,w)$ is the state reached from $q$ after reading $w$.
A word $x\in\Sigma^n$ is accepted by the DFA if
$\delta^*(q_0,x)\in F$.  On input $x$, the DFA starts at $y_0=q_0$ and visits
$y_i\coloneqq\delta^*(q_0,x_1\cdots x_i)$ for $i=1,\ldots,n$.  The \textbf{run}
of $\mathcal A$ on $x$ is $(x,\,y_0,y_1,\ldots,y_n)$.

\section{Sampling Regular Languages in Two Rounds with Revision}
\label{sec:revision}

We show that, for every binary regular language $L$, DLMs with
revision can sample $\Pair_{L,n}$ in two rounds without CoT.  This lifts the two-round result of \citet{jiang2026dlm}
for DLMs with revision from parity to the entire class of binary regular
languages.  Our proof techniques also yield several further contributions to
the study of constant-depth sampling of finite-state distributions
(\Cref{app:ac0-sampling-results}).

\begin{restatable}{theorem}{revisionuppertheorem}
\label{thm:revision-upper}
For every binary regular language $L$, there is a DLM family
$(S_n)_{n\geq1}$ with $\rho=\circlearrowleft$ that samples $\Pair_{L,n}$
without CoT and uses $D_n=2$ decoding rounds for every $n$.
Consequently,
$R^{\circlearrowleft}(\Pair_L)\in O(1)$.
\end{restatable}

Before giving the formal proof, we use parity to illustrate how a DLM with
revision can sample the input--output pair distribution of a regular language
in two rounds.

\emph{Example.} In the first round, sample independent fair bits
$U_1,\ldots,U_n$ in the $n$ word positions.  In the second round, overwrite
the word positions with $X$ and
fill the label position with $Y$, where
\begin{equation*}
  (X_1,\ldots,X_n,Y)
  =(U_1,U_1\oplus U_2,\ldots,U_{n-1}\oplus U_n,U_n).
\end{equation*}
The seed-to-word map $U\mapsto X$ is bijective, so the word $X$ is uniform, and
$Y=U_n=\bigoplus_{i=1}^n X_i$.

\subsection{Proof by Reduction}
At a high level, the proof of \Cref{thm:revision-upper} reduces two-round
sampling to the following randomized-$\AC^0$ run-sampling result for a DFA
recognizing $L$.

\begin{restatable}{proposition}{dfaruntheorem}
\label{thm:dfa-run}
For every DFA $\mathcal A$ over $\bits$, there is a
randomized-$\AC^0$ circuit family $(C_n)_{n\geq1}$ such that each circuit
$C_n$ takes $n$ fair bits and exactly samples the run of $\mathcal A$ on a
uniform word $X\sim\Unif(\bits^n)$.
\end{restatable}

To prove \Cref{thm:dfa-run}, a first attempt is to sample a
uniform word $X$ and then compute the recurrence
$y_i=\delta(y_{i-1},X_i)$.  This approach would require the recurrence to be
computable in $\AC^0$, which would place every regular language in $\AC^0$.
In general, this is impossible.

Nevertheless, the run of a DFA with an aperiodic transition monoid is
computable in $\AC^0$ \citep{barrington1992regular}.  We define this property
and then formalize this lemma.  Its proof appears in
\Cref{app:revision-proofs}.

\begin{definition}[Transition monoid and aperiodicity]
For a DFA
$\mathcal A=(Q,\Sigma,\delta,q_0,F)$, each word $u\in\Sigma^*$ induces the
transformation $T_u(q)\coloneqq\delta^*(q,u)$.
These transformations form the finite transition monoid
\begin{equation}
  M_{\mathcal A}\coloneqq\{T_u:u\in\Sigma^*\},
  \qquad
  T_{uv}=T_v\circ T_u.
  \label{eq:transition-monoid}
\end{equation}
$M_{\mathcal A}$ is aperiodic if each element $a$ satisfies
$a^{j+1}=a^j$ for some $j\geq 1$ \citep{schutzenberger1965finite}.
\end{definition}

\begin{restatable}{lemma}{aperiodicevaluationlemma}
\label{lem:aperiodic-evaluation}
Let $\mathcal B$ be a DFA with state set $H$, alphabet $\Sigma$, transition
function $\tau$, and an aperiodic transition monoid.  There is an $\AC^0$
circuit family that, given a start state
$s\in H$ and a word $u\in\Sigma^n$, outputs the
state $\tau^*(s,u)$ reached from $s$ after reading $u$.
\end{restatable}

We exploit this result by reducing run sampling for $\mathcal A$ to run
sampling for a hidden DFA $\mathcal B$ whose transition monoid is aperiodic,
so \Cref{lem:aperiodic-evaluation} lets us compute the entire run of
$\mathcal B$ in $\AC^0$ by evaluating all prefixes of its input block sequence
in parallel.  Specifically, $\mathcal B$ has a finite state set $H$, takes
$b$-bit input blocks for a constant $b$, and has a projection $\phi:H\to Q$.
To represent $\mathcal A$, the projected state reached from any hidden state
$h$ after a uniform block must have the same distribution as the state
reached by $\mathcal A$ from $\phi(h)$ after a uniform $b$-bit block.
\Cref{lem:aperiodic-block-representation} formalizes the construction of
$\mathcal B$.

\begin{restatable}{lemma}{aperiodicblocklemma}
\label{lem:aperiodic-block-representation}
For a DFA $\mathcal A=(Q,\bits,\delta,q_0,F)$, there are a constant
block length $b$, a hidden DFA $\mathcal B$ with state set $H$ and transition
function $\tau:H\times\bits^b\to H$, and a surjective projection
$\phi:H\to Q$ such that
\begin{enumerate}
  \item for every $h\in H$ there is a bijection
  $\pi_h:\bits^b\to\bits^b$ such that, for all $w\in\bits^b$,
  \begin{equation}
    \phi\bigl(\tau(h,w)\bigr)
    =
    \delta^*(\phi(h),\pi_h(w)),
    \label{eq:block-projection}
  \end{equation}
  \item the transition monoid of $\mathcal B$ is aperiodic.
\end{enumerate}
\end{restatable}

The
full proof of \Cref{lem:aperiodic-block-representation} appears in
\Cref{app:revision-proofs}. To give an example, we use parity to show how a hidden DFA satisfies this lemma.

\emph{Example.} The parity DFA has $Q=\bits$, initial and
accepting state $0$, and $\delta(s,a)=s\oplus a$.  Take $b=1$, $H=\bits$,
$\phi(h)=h$, $\tau(h,u)=u$, and $\pi_h(u)=h\oplus u$.  Then $\pi_h$ is a
bijection and $\phi(\tau(h,u))=u=\delta(\phi(h),\pi_h(u))$.
For each fixed $h$ and uniform bit $U$, the bijection makes $\pi_h(U)$
uniform, so the
projected hidden transition has the same distribution as the parity DFA's
transition under a uniform input bit.  Every nonempty hidden input resets
the state to its last bit, so $\mathcal B$ is
aperiodic.  Its prefix states are $h_i=U_i$, recovering the two-round
parity sampler above.

\emph{Remark.} Restricting \Cref{lem:aperiodic-block-representation} to
the modular-counting languages
$L_q=\{x\in\bits^*:|x|_1\equiv0\pmod q\}$, where $q\geq2$ and
$|x|_1$ counts the ones in $x$, provides an intermediate case for
understanding the general construction and proof.  The parity construction
motivates the extension to $L_q$.  This extension groups input bits into
blocks, a technique that motivates the extension to
arbitrary regular languages.  For readers interested in the details,
\Cref{app:modq-example} gives the explicit block transitions for $L_q$ and
shows how they yield two-round sampling.

Given $\mathcal B$, the sampler processes the fair bits in blocks and computes
their boundary states in parallel.  We sketch the proof of \Cref{thm:dfa-run}
below.  The full proof appears in \Cref{app:revision-proofs}.

\begin{proof}[Proof sketch of \Cref{thm:dfa-run}]
Write $n=bm+r$ with $0\leq r<b$, and fix a hidden state
$\iota(q)\in\phi^{-1}(q)$ for every $q\in Q$.  Partition the $n$ fair bits
into $m$ hidden blocks $u_1,\ldots,u_m\in\bits^b$ and a tail
$v\in\bits^r$.
Starting from the hidden state $h_0=\iota(q_0)$, the sampler runs $\mathcal B$ on the
blocks and obtains the prefix states
$h_j=\tau^*(\iota(q_0),u_1\cdots u_j)$.  Since $\mathcal B$ is aperiodic,
all of them are computable in parallel by $\AC^0$ circuits
(\Cref{lem:aperiodic-evaluation}). The blocks are then decoded in parallel.  The bijection $\pi_{h_{j-1}}$ of
\Cref{eq:block-projection} projects the hidden block $u_j$ to a block
$w_j$, and running $\delta$ on $w_j$ from the boundary state
$y_{(j-1)b}=\phi(h_{j-1})$ computes the states
$y_{(j-1)b+1},\ldots,y_{jb-1}$.

Conditioned on the preceding blocks, the hidden block $u_j$ remains uniform,
and the bijection $\pi_{h_{j-1}}$ preserves its distribution.  Hence the
concatenated word $w_1\cdots w_m v$ is uniform on $\bits^n$.
The maps $\tau$, $\pi_h$, and $\delta$ are represented by constant-size tables hardwired into the circuit,
and each block is processed in constant depth, so the sampler is a
randomized-$\AC^0$ circuit family.
\end{proof}

Finally, a DLM with revision implements $C_n$ in two rounds to prove
\Cref{thm:revision-upper}.  It first samples $C_n$'s fair-bit input, then
overwrites the seed positions with the output word and fills the label position
with its acceptance bit.

\begin{proof}[Proof of \Cref{thm:revision-upper}]
Let $\mathcal A=(Q,\bits,\delta,q_0,F)$ recognize $L$, and let $(C_n)_{n\geq1}$
be the circuit family given by \Cref{thm:dfa-run}.
In the first round, the policy selects the first $n$ positions and their
predictors reveal independent fair bits, which form the random input to
$C_n$.  In the second round, the policy selects all $n+1$ positions.  The
predictors overwrite the first $n$ positions with the word $x$ in the run
produced by $C_n$, and the predictor at the last position outputs
$\ind[y_n\in F]$.  These outputs are deterministic $\AC^0$ functions of the
first-round bits.  The terminal sequence has law $\Pair_{L,n}$.
\end{proof}

% In general, the bound of
% \cref{thm:revision-upper} cannot be tightened to one round, as parity shows.
% A single round produces a product distribution, whereas $\Pair_{L,n}$ for
% parity is not a product distribution.

\paragraph{Remasking.}
Besides revision, remasking is another decoding design that allows a DLM to
return a revealed position to the masked state and decode it again in a later round
\citep{wang2025remasking,huang2026remedi}.
In a \textbf{DLM with remasking}, the policy $F$ may likewise select revealed
positions to remask, but the local predictor $p^{(i)}$ at each such position
outputs only $\mask$ rather than a token in
$\bits$.  The position can receive a new bit in a later round.

By adding only a constant number of CoT positions, a DLM with remasking can
also exactly sample $\Pair_{L,n}$ in four rounds
(\Cref{thm:remasking-pair}).  This result
shows that constant-round sampling extends across these DLM decoding designs that revisit revealed
positions.

% \begin{restatable}{theorem}{remaskingpairtheorem}
% \label{thm:remasking-pair}
% For every binary regular language $L$, there is a DLM family with remasking
% that samples $\Pair_{L,n}$ exactly in four rounds using three binary CoT
% positions.
% \end{restatable}

% \subsection{Markov chains}
% \label{sec:markov-characterization}

% \begin{theorem}[Markov trajectory characterization]
% \label{thm:markov-characterization}
% A finite Markov chain admits, for every length $n$, an exact
% randomized-$\AC^0$ sampler for $\Path_n(\mathcal M)$ of size polynomial in
% $n$ if and only if it is path-dyadic.
% \end{theorem}

% \begin{proof}
% See \Cref{thm:markov-ac0-sampler}.
% \end{proof}

\section{Limits of DLMs without Revision}
\label{sec:limits-no-revision}

The two-round sampler with revision sets a benchmark for regular-language
sampling.  In this section, we establish a round-complexity separation between DLMs with and
without revision and show that a small CoT budget cannot eliminate it.  We also
discuss a separation between ARMs and DLMs.

\subsection{Tight Superconstant Round Complexity without Revision}
\label{sec:no-revision}

This subsection shows that, with a constant CoT budget, DLMs without revision
may require superconstant rounds to exactly sample $\Pair_{L,n}$.

\begin{theorem}
\label{cor:tight-round-characterization}
For every binary regular language $L$, the round complexity satisfies
$R^{\times}(\Pair_L)\in O(1)$ if $L\in\AC^0$.  If $L\notin\AC^0$, then
\begin{equation*}
  R^{\times}(\Pair_L)
  \in
  \Theta\!\left(\frac{\log n}{\log\log n}\right).
\end{equation*}
\end{theorem}

\begin{proof}
If $L\in\AC^0$, a DLM samples the uniform word $X$ in the first round, and in the second
round its label predictor outputs $f_L(X)$, computed by an $\AC^0$ circuit.
For $L\notin\AC^0$, the matching bounds follow from
\Cref{thm:no-revision-lower,thm:no-revision-upper}.
\end{proof}

For $L\notin\AC^0$, the lower bound is connected to the circuit complexity of $f_L$.
Without revision, a DLM cannot reuse revealed positions as workspace, and
sampling $\Pair_{L,n}$ becomes as hard as computing $f_L$, as described below.  
Intuitively, such a model essentially samples a word $X$ first
and then computes $f_L(X)$.

\begin{lemma}
\label{thm:sampling-to-cover}
Consider a DLM family $S$ without revision that exactly samples $\Pair_{L,n}$
with CoT budget $(k_n)_{n\geq1}$.  For every $n$, there are Boolean circuits
$(T_{n,b})_{b\in\bits^{k_n}}$ of size polynomial in $n+k_n$ and depth
$O(D_n)$ such that
\begin{equation*}
  c=f_L(x)
  \quad\Longleftrightarrow\quad
  T_{n,b}(x,c)=1\ \text{for some }b\in\bits^{k_n}.
\end{equation*}
% When $D_n=O(1)$, the circuits $(T_{n,b})$ form an $\AC^0$ family.
\end{lemma}

\begin{proof}
Fix $n$, a CoT string $b\in\bits^{k_n}$, and a candidate output
$z=(x,c)\in\bits^{n+1}$.  We construct $T_{n,b}$ to test whether $S_n$
can produce $z$ with CoT transcript $b$.

The policy is deterministic and revealed bits never change, so $(b,z)$
determines one candidate trace.
Set $w\gets\mask^{n+1+k_n}$.  In each round, compute the set of selected
positions $I=F_n(w)$ and check,
for every $i\in I$, that the predictor at $i$ can output the prescribed bit.
Then fill these positions with their prescribed bits.  Reject if any check
fails or if any positions remain masked after the final round.

Each local check can be implemented by an explicit circuit.  Let the circuit
$C_{n,i}(w,r)$ implement the predictor at position $i$, padded to use
$s_n=O(\log n)$ fair bits.
For $a\in\bits$, the check is
\begin{equation*}
  \ind[p_n^{(i)}(a\mid w)>0]
  =\bigvee_{r\in\bits^{s_n}}\ind[C_{n,i}(w,r)=a].
\end{equation*}
Each local check has polynomial size and constant depth because
$2^{s_n}=\poly(n)$, and the checks within a round run in parallel.  Since a
no-revision trace has at most $n+1+k_n$ nonempty rounds, unrolling it yields
a circuit of size polynomial in $n+k_n$ and depth $O(D_n)$.
\end{proof}

\begin{restatable}{theorem}{norevisionlowertheorem}
\label{thm:no-revision-lower}
For a binary regular language $L$ outside $\AC^0$, sampling
$\Pair_L$ without revision with a constant CoT budget has round complexity
$R^{\times}(\Pair_L)\in\Omega(\log n/\log\log n)$.
\end{restatable}

\begin{proof}
For a constant CoT budget, the circuits in
\Cref{thm:sampling-to-cover} can be combined into a polynomial-size Boolean
circuit family of depth $O(D_n)$ recognizing $L$.  Applying the regular-language
depth lower bound (\Cref{lem:regular-language-depth}) yields the claimed
round lower bound.
\end{proof}

The $\Omega(\log n/\log\log n)$ lower bound is matched by
\Cref{thm:no-revision-upper} (with the full proof in
\Cref{app:no-revision-construction}).
Together, these results lift the parity result of \citet{jiang2026dlm} for
DLMs without revision to the entire class of binary regular languages and
determine the tight round complexity for every language in the class.

\begin{restatable}{theorem}{norevisionuppertheorem}
\label{thm:no-revision-upper}
For every binary regular language $L$, there is a DLM family without revision
that samples $\Pair_{L,n}$ without CoT in $O(\log n/\log\log n)$ decoding
rounds for every $n$.  Consequently, the round complexity satisfies
$R^{\times}(\Pair_L)\in O(\log n/\log\log n)$.
\end{restatable}

\subsection{Near-Linear CoT is Required to Replace Revision}
\label{sec:cot-complexity}

The results in \Cref{sec:revision} and \Cref{sec:no-revision} establish a
round-complexity gap between DLMs with and without revision.  This subsection
shows that adding a small number of CoT positions to DLMs without revision
does not eliminate the gap.  A near-linear CoT budget is necessary,
and this bound is tight up to polylogarithmic factors.

\begin{theorem}
\label{thm:essential-linear-cot}
For a binary regular language $L$ outside $\AC^0$, $n$ binary CoT
positions suffice for a two-round DLM family without revision that samples
$\Pair_{L,n}$, whereas $O(n^{1-\theta})$ CoT positions do not suffice for
constant-round sampling for any constant $\theta>0$.
\end{theorem}

The lower and upper bounds follow from
\Cref{thm:model-cot-lower,thm:cot-upper}, respectively. We first give the lower bound.  By \Cref{thm:sampling-to-cover}, fixing a CoT
string yields a shallow circuit that accepts only correctly labeled pairs.
The circuits for all CoT strings cover every such pair.  By
\Cref{lem:regular-language-cover}, for $L\notin \AC^0$, this requires
$2^{\Omega(n/(\log n)^C)}$ polynomial-size constant-depth circuits for some
constant $C>0$, yielding the CoT lower bound. The full proof is given in \Cref{app:cot-proofs}.

\begin{restatable}{theorem}{cotlowertheorem}
\label{thm:model-cot-lower}
For a binary regular language 
% $L$ outside $\AC^0$
$L\notin \AC^0$
, consider a DLM family
$S$ without revision that exactly samples $\Pair_{L,n}$ and has
$R_S(n)\in O(1)$.
There is a fixed integer $i_S\geq0$ such that
\begin{equation*}
  K_S(n)
  =\Omega_S\!\left(\frac{n}{(\log n)^{i_S}}\right).
\end{equation*}
In particular, $S$ does not have CoT complexity $O(n^{1-\theta})$ for any
constant $\theta>0$.
\end{restatable}

The lower bound is matched up to polylogarithmic factors by
\Cref{thm:cot-upper}.  Its proof adapts the construction for DLMs with revision
in \Cref{lem:aperiodic-block-representation}, as formalized in
\Cref{lem:block-preserving-dfa-map}.  The full proof appears in
\Cref{app:aperiodic-construction}.

\begin{restatable}{theorem}{cotuppertheorem}
\label{thm:cot-upper}
For every binary regular language $L$ and every fixed integer $i\geq0$,
there is a two-round DLM family without revision that samples $\Pair_{L,n}$
using $O_L(n/(\log n)^i)$
CoT positions.  For $i=0$, the construction
can use exactly $n$ CoT positions.
\end{restatable}

\subsection{Comparison with Autoregressive Models}
\label{subsec:arm-comparison}
% \begin{wraptable}[10]{r}{0.57\textwidth}
%   \vspace{-2\baselineskip}
%   \caption{Round-complexity comparison across models and CoT budgets for
%   $\Pair_{L,n}$ when $L\notin\AC^0$.}
%   \label{tab:arm-dlm-rounds}
%   \centering
%   \begin{tabular}{@{}ccc@{}}
%     \toprule
%     \multirow{2}{*}{Model} & \multirow{2}{*}{CoT budget} & Round \\
%     & & complexity \\
%     \midrule
%     ARM & $O(n)$ & $\Theta(n)$ \\
%     DLM w/o revision & $0$ & $\Theta(\log n/\log\log n)$ \\
%     DLM w/o revision & $O(n)$ & $\leq 2$ \\
%     DLM w/ revision & $0$ & $\leq 2$ \\
%     \bottomrule
%   \end{tabular}
% \end{wraptable}
\begin{table}[t]
  \centering
  \caption{Round-complexity comparison for
  $\Pair_{L,n}$ when $L\notin\AC^0$.}
  \label{tab:arm-dlm-rounds}
  \begin{tabular}{ccc}
    \toprule
    Model & CoT budget & Round complexity \\
    \midrule
    ARM & $O(n)$ & $\Theta(n)$ \\
    DLM w/o revision & $0$ & $\Theta(\log n/\log\log n)$ \\
    DLM w/o revision & $O(n)$ & $\leq 2$ \\
    DLM w/ revision & $0$ & $\leq 2$ \\
    \bottomrule
  \end{tabular}
\end{table}
An ARM generates one token per round from left to right, so sampling
$\Pair_{L,n}$ with $k_n$ CoT positions takes $n+1+k_n$ rounds.  In particular,
it requires at least $n+1$ rounds regardless of its CoT budget.  This
sequential decoding constraint separates ARMs from DLMs, which can decode
many tokens in a single round and therefore sample the same distributions
in sublinear or even constant rounds.

For every binary regular language $L$, $n$ CoT positions suffice for an ARM
to sample $\Pair_{L,n}$ in $2n+1$ rounds (\cref{lem:arm-round-upper}).
\Cref{tab:arm-dlm-rounds} compares the
round bounds for ARMs and DLMs.
% it requires at least $n+1$ rounds regardless of its CoT budget.
% In fact, $n$ CoT positions suffice for an ARM
% to sample $\Pair_{L,n}$ in $2n+1$ rounds (\Cref{lem:arm-round-upper}).
% Therefore, the sequential decoding constraint of decoder architecture separates ARMs from DLMs.
% \Cref{tab:arm-dlm-rounds} compares the
% round bounds for ARMs
% % , DLMs without revision, and DLMs with revision.
% and DLMs.

\section{A Round Separation for Approximate Conditional Sampling}
\label{sec:approximate-sampling}

We have characterized the gap between DLMs with and without revision for
% exact
sampling $\Pair_{L,n}$, including tight round bounds
(\Cref{sec:revision,sec:no-revision}) and the CoT budgets under which the
gap persists (\Cref{sec:cot-complexity}).  Conditioning
% input
the uniform word $X$ on
$f_L(X)=1$ gives 
% the distribution
$\Word_{L,n}$, another standard sampling target
studied in the theory of regular languages \citep{goldwurm2001circuit,bernardi2012linear,oudinet2013dichotomic}.  We show that revision can also yield
a round-complexity gap for approximate sampling of this distribution.

For any fixed TV error $0<\epsilon<1$, two rounds and a constant CoT budget
suffice with revision (\Cref{thm:two-round-approximate}).  In contrast, for the regular language $0^*1^*$,
reaching the same error without revision requires $\Omega(\log n)$ rounds
with any constant CoT budget (\Cref{thm:change-point-lower}).
The full proofs are given in
\Cref{app:approximate-revision-proof,app:change-point-proof}.

\begin{restatable}{theorem}{approximaterevisiontheorem}
\label{thm:two-round-approximate}
For every binary regular language $L$ and error tolerance $0<\epsilon\le1/2$, there is
a DLM family with revision that
$\epsilon$-approximately samples $\Word_{L,n}$ in two rounds using
$O_L(\log(1/\epsilon))$ CoT positions.  The policy and predictor circuits have size
$\poly_L(n,1/\epsilon)$ and depth $O_L(1)$.
\end{restatable}

\begin{restatable}{theorem}{changepointlowertheorem}
\label{thm:change-point-lower}
For the language $L=0^*1^*$, every constant CoT bound $K$, and every error
tolerance $0<\epsilon<1$, any
DLM family $S=(S_n)_{n\geq1}$ without revision that
$\epsilon$-approximately samples $\Word_{L,n}$ with $k_n\le K$ CoT positions
must use $D_n=\Omega_{K,\epsilon}(\log n)$ decoding rounds.  This lower bound
holds even when the policies and predictors are computationally
unrestricted.
\end{restatable}

\section{Related Work}

\paragraph{Remasking and revision in DLMs.}
Without remasking or revision, decoded tokens remain fixed, allowing early
errors to affect later predictions \citep{wang2025remasking,bie2026llada2}.
Wang et al. address this by remasking decoded tokens for resampling, while
Bie et al. edit them directly.
Through PRAM simulations, \citet{yang2025powerful} show that standard MDMs can
match the parallel time of editable MDMs by storing the computation history in
additional sequence positions.
\citet{jiang2026dlm} show that remasking or revision lets DLMs reuse token
positions as working memory and reduces round complexity of sampling the
distribution $\Pair_{\mathsf{PARITY},n}$ compared with no-revision decoding.

\paragraph{Transformer expressiveness.}
Circuit complexity provides a framework for analyzing Transformer
expressiveness. For constant-depth, constant-precision Transformers of polynomial width,
\citet{li2024cot} show that their recognition power is exactly
$\AC^0$. They also show that CoT enables the simulation of Boolean circuits
with a number of steps proportional to circuit size.
For masked DLMs, \citet{svete2026reasoning} relate their reasoning power
to CoT and looped Transformers and establish an $O(\log n)$-round upper
bound for regular-language recognition.

\paragraph{Recognition and sampling of regular languages.}
A regular language belongs to $\AC^0$ if and only if its stable syntactic
semigroup is aperiodic \citep{barrington1992regular,straubing1994finite}.
Sampling can be easier than recognition, as illustrated by parity, which
lies outside $\AC^0$ but whose input--output pair distribution admits an
exact randomized-$\AC^0$ sampler \citep{viola2012complexity}.
For uniform generation of accepted words, \citet{goldwurm2001circuit}
study logspace-uniform probabilistic Boolean circuits with fair bits,
allowing failure while ensuring exact uniformity on successful outputs.

\section{Conclusion}

Within our circuit model and with a constant CoT budget, revision lowers the
round complexity of exact input--output pair sampling for every regular
language outside $\AC^0$.  For approximate uniform accepted-word sampling, a gap holds for
the language $L=0^*1^*$ even with computationally unrestricted policies and predictors
and a constant CoT budget.

Our proofs trace these gaps to how DLMs with and without revision use workspace.
Revision lets a DLM first store random bits in its output positions and then
overwrite them with the sample computed from those bits.  Without revision, a
constant CoT budget does not remove the round cost of recognizing a language
outside $\AC^0$.
For input--output pair sampling, more CoT positions can store intermediate
results, but closing the round gap requires a near-linear budget.

Together, these results provide a theoretical framework for understanding how
revision reduces sequential computation and expands the scope of
parallel speedups achievable by DLMs.

\bibliography{references}
\bibliographystyle{plainnat}

\clearpage
\appendix
\section{Sampling with Revision and Remasking}
\label{app:revision-proofs}

The two-round revision bound in \cref{thm:revision-upper} rests on the DFA
run sampler of \cref{thm:dfa-run}.
\Cref{app:modq-example} first illustrates the block representation for
modular counting, where transitions can be reassigned on the original
state set.  \Cref{app:block-representation} then proves
\cref{lem:aperiodic-block-representation} for arbitrary DFAs by introducing
hidden states, and \cref{app:dfa-run-sampling} uses this representation to
prove \cref{thm:dfa-run}.
Finally, \cref{app:remasking} proves the four-round remasking bound in
\cref{thm:remasking-pair}.

\subsection{Two-round revision sampling for modular counting}
\label{app:modq-example}

\Cref{thm:modq-revision} gives an explicit instance of
\cref{lem:aperiodic-block-representation} for modular counting.
It shows how state-dependent block bijections turn the residue DFA's cyclic
transitions into order-preserving block maps while retaining the original
states and block-transition counts.  The $q=5$ calculation makes these
maps concrete before the proof implements the two-round sampler of
\cref{thm:revision-upper}.

\begin{theorem}[Two-round revision sampling for $\mathrm{MOD}_q$]
\label{thm:modq-revision}
Let $q\ge2$ be an integer and let
$L_q\coloneqq\{x\in\bits^*:|x|_1\equiv0\pmod q\}$, where $|x|_1$ is
the number of ones in $x$.  The residue DFA
$\delta(s,a)=s+a\pmod q$ on $Q=\mathbb Z_q$ admits an aperiodic block
representation satisfying \cref{lem:aperiodic-block-representation} with
$b=2q$, $H=Q$, and $\phi=\mathrm{id}$.
Consequently, for every $n\ge1$, $\Pair_{L_q,n}$ has a randomized-$\AC^0$
sampler using $n$ fair bits, with depth $O_q(1)$ and size $n^{O_q(1)}$.
A DLM with revision samples this distribution exactly in two rounds
without CoT.
\end{theorem}

\begin{proof}
The DFA has states $Q=\mathbb Z_q$, initial state $0$, accepting set
$\{0\}$, and transition $\delta(s,a)=s+a\pmod q$.

\paragraph{Block counts.}
Set $b=2q$ and let $N^b(s,t)$ denote the number of length-$b$ blocks
taking state $s$ to state $t$.  With residue subscripts interpreted modulo
$q$, define
\begin{equation}
  c_d\coloneqq|\{w\in\bits^{2q}:|w|_1\equiv d\pmod q\}|,
  \qquad N^b(s,t)=c_{t-s}.
  \label{eq:modq-counts}
\end{equation}
The binomial counts are
\begin{equation}
  c_0=\binom{2q}{q}+2,
  \qquad
  c_d=\binom{2q}{d}+\binom{2q}{q-d}
  \quad(1\le d<q).
  \label{eq:modq-binomial}
\end{equation}
They satisfy
\begin{equation}
  c_d=c_{-d},
  \qquad c_0\ge c_1\ge\cdots\ge c_{\lfloor q/2\rfloor}.
  \label{eq:modq-radial}
\end{equation}
To verify the inequalities, first note that
$c_0-c_1=\frac{1}{q+1}\binom{2q}{q}+2-2q\ge0$.
Indeed, the Catalan numbers satisfy
$\operatorname{Cat}_1=1$ and
$\operatorname{Cat}_q/\operatorname{Cat}_{q-1}=2(2q-1)/(q+1)\ge2$
for $q\ge2$, so $\operatorname{Cat}_q\ge2^{q-1}\ge2q-2$.
For $1\le r<\lfloor q/2\rfloor$, put
$\Delta_k=\binom{2q}{k}-\binom{2q}{k-1}$.  Then
$c_r-c_{r+1}=\Delta_{q-r}-\Delta_{r+1}$, and
\begin{equation*}
  \frac{\Delta_{q-r}}{\Delta_{r+1}}
  =\frac{(2r+1)(2q-r)}{(q+r+1)(2q-2r-1)}
    \prod_{j=1}^{q-2r-1}\frac{q+r+j}{r+1+j}
  \ge\frac{(2r+1)(2q-r)}{(r+2)(2q-2r-1)}>1.
\end{equation*}
The lower bound keeps the first factor in the product and bounds every
remaining factor by $1$.  This proves \cref{eq:modq-radial}.

\paragraph{An order compatible with the counts.}
Order the states by the zigzag chain
\begin{equation}
  \xi_0\prec\xi_1\prec\cdots\prec\xi_{q-1},
  \qquad (\xi_0,\xi_1,\ldots)=(0,1,-1,2,-2,\ldots),
  \label{eq:modq-order}
\end{equation}
listing each residue once.  For even $q$, the final state is $q/2$.
Let $P_k\coloneqq\{\xi_0,\ldots,\xi_k\}$ and define
\begin{equation}
  G_s(\xi_k)\coloneqq\sum_{t\in P_k}c_{t-s}.
  \label{eq:modq-cumulative}
\end{equation}
We claim that for each adjacent pair $s\prec s'$ and every $k$,
\begin{equation}
  G_s(\xi_k)\ge G_{s'}(\xi_k).
  \label{eq:modq-ordered-counts}
\end{equation}
The prefixes are intervals of residues,
$P_{2j}=\{-j,\ldots,j\}$ and $P_{2j+1}=\{-j,\ldots,j+1\}$.
For an even prefix, symmetry and cancellation give
\begin{equation*}
  G_r(\xi_{2j})=G_{-r}(\xi_{2j}),
  \qquad
  G_{-r}(\xi_{2j})-G_{r+1}(\xi_{2j})
  =c_{j-r}-c_{j+r+1}\ge0.
\end{equation*}
The inequality follows from \cref{eq:modq-radial}, since for every adjacent
step $-r\prec r+1$ the valid indices satisfy
$2\max\{j,r\}\le q-1$, and hence
$|j-r|\le\min\{j+r+1,q-j-r-1\}$.
For an odd prefix, reflection around $1/2$ and cancellation instead give
\begin{equation*}
  G_{-r}(\xi_{2j+1})=G_{r+1}(\xi_{2j+1}),
  \qquad
  G_r(\xi_{2j+1})-G_{-r}(\xi_{2j+1})
  =c_{j+1-r}-c_{j+r+1}\ge0.
\end{equation*}
Here an adjacent step $r\prec-r$ satisfies
$2\max\{j+1,r\}\le q$, so
$|j+1-r|\le\min\{j+r+1,q-j-r-1\}$.
These two cases cover all adjacent pairs and prove
\cref{eq:modq-ordered-counts}.

\paragraph{Reassigning a common block rank.}
Give each block $u\in\bits^b$ its lexicographic rank
$\rho(u)\in\{0,\ldots,2^b-1\}$, and set $G_s(\xi_{-1})=0$.
Define the new transition by
\begin{equation}
  \tau(s,u)=\xi_k
  \quad\Longleftrightarrow\quad
  G_s(\xi_{k-1})\le\rho(u)<G_s(\xi_k).
  \label{eq:modq-rank-map}
\end{equation}
The same rank is used at every starting state.  If
$s\prec s'$ and $\tau(s',u)=\xi_k$, then
$\rho(u)<G_{s'}(\xi_k)\le G_s(\xi_k)$, so
$\tau(s,u)\preceq\tau(s',u)$.
Every block map therefore preserves the order, as does every composition.
An order-preserving map $g$ on a chain of $q$ states has no cycle of length
greater than one.  Every orbit therefore reaches a fixed point within
$q-1$ steps, so $g^{q-1}=g^q$.  Thus the transition monoid is aperiodic.

For $q=5$, we use blocks of length $10$ and the order
$0\prec1\prec4\prec2\prec3$.  The residue counts are
\begin{equation*}
  (c_0,c_1,c_2,c_3,c_4)=(254,220,165,165,220).
\end{equation*}
\Cref{tab:mod5-cumulative} displays all interval endpoints in
\cref{eq:modq-rank-map}.  For example, a block of rank $450$ induces
\begin{equation*}
  (\tau(0,u),\tau(1,u),\tau(4,u),\tau(2,u),\tau(3,u))
  =(1,1,4,4,4),
\end{equation*}
which is nondecreasing in the stated order.
\begin{table}[ht]
  \centering
  \caption{Cumulative block counts for $\mathrm{MOD}_5$.
  Rows and columns follow $0\prec1\prec4\prec2\prec3$.
  Each column is nonincreasing down the rows, so a common rank defines an
  order-preserving transition.}
  \label{tab:mod5-cumulative}
  \begin{tabular}{c r r r r r}
    \toprule
    Starting state $s$ & $G_s(0)$ & $G_s(1)$ & $G_s(4)$ & $G_s(2)$ & $G_s(3)$ \\
    \midrule
    $0$ & 254 & 474 & 694 & 859 & 1024 \\
    $1$ & 220 & 474 & 639 & 859 & 1024 \\
    $4$ & 220 & 385 & 639 & 804 & 1024 \\
    $2$ & 165 & 385 & 550 & 804 & 1024 \\
    $3$ & 165 & 330 & 550 & 770 & 1024 \\
    \bottomrule
  \end{tabular}
\end{table}

\paragraph{Recovering the original transitions.}
For each starting state $s$ and destination $t$, the two sets
\begin{equation*}
  \{u\in\bits^b:\tau(s,u)=t\},
  \qquad
  \{w\in\bits^b:\delta^*(s,w)=t\}
\end{equation*}
both have size $c_{t-s}$.  Match their elements in lexicographic order.
Taking the union of these matchings over $t$ gives a bijection
$\pi_s:\bits^b\to\bits^b$ satisfying
\begin{equation}
  \tau(s,u)=\delta^*(s,\pi_s(u))
  =s+|\pi_s(u)|_1\pmod q.
  \label{eq:modq-projection}
\end{equation}
This is precisely \cref{eq:block-projection} with $H=Q$ and
$\phi=\mathrm{id}$.  The bijection depends on $s$, so the construction
reassigns block labels separately at each state.  It preserves the
transition counts from every state while changing the maps induced by
individual labels.

For the block $u=0111000010$ of rank $450$ in the $q=5$ example, this
matching gives $\pi_0(u)=1110100101$ and $\pi_4(u)=0100101110$.
The first decoded block has six ones and moves state $0$ to $1$.
The second has five ones and leaves state $4$ at $4$, as prescribed by
the same common-rank map above.

\paragraph{From the representation to two rounds.}
Write $n=bm+r$ with $0\le r<b$ and partition the $n$ fair bits into
$u_1,\ldots,u_m\in\bits^b$ and a tail $v\in\bits^r$.
Compute the boundary states and decode the blocks by
\begin{equation*}
  h_0=0,\qquad
  h_j=\tau^*(0,u_1\cdots u_j),\qquad
  w_j=\pi_{h_{j-1}}(u_j),\qquad
  x=w_1\cdots w_m v.
\end{equation*}
By \cref{lem:aperiodic-evaluation}, all $h_j$ can be computed in parallel
in $\AC^0$, after which each $w_j$ is a lookup.
Equation~\eqref{eq:modq-projection} ensures
that $h_j$ is the residue of the decoded prefix $w_1\cdots w_j$.
The tail lookup gives the acceptance bit
$\beta=\ind[h_m+|v|_1\equiv0\pmod q]$.
Given $x=w_1\cdots w_m v$, recover the seed successively from $h_0=0$
using $u_j=\pi_{h_{j-1}}^{-1}(w_j)$ and $h_j=\tau(h_{j-1},u_j)$.
The tail is unchanged, so the seed-to-word map is a bijection of $\bits^n$.
Hence $x$ is uniform and $(x,\beta)$ has law $\Pair_{L_q,n}$.

Following the conversion in the proof of \cref{thm:revision-upper}, the
first round reveals the $n$ fair seed bits in the first $n$ positions.
The second round overwrites those positions with $x$ and
reveals $\beta$ in the last position.  The construction uses block length
$2q$, $q$ hidden states, $n$ fair bits, two rounds, and no CoT positions.
The local tables for $\tau$ and $\pi_s$ have $q2^{2q}$ entries, each storing
a destination state and a $2q$-bit output block.  Together with the
aperiodic prefix circuits, they give depth $O_q(1)$ and size
$n^{O_q(1)}$.  These circuit bounds treat $q$ as independent of $n$.
\end{proof}

\subsection{Aperiodic block representation}
\label{app:block-representation}

\Cref{thm:modq-revision} uses the symmetry of the residue counts to order
the original states.  For arbitrary DFAs, the proof of
\cref{lem:aperiodic-block-representation} introduces hidden states to
control the transition maps within each component.

\Cref{lem:aperiodic-evaluation} supplies parallel state evaluation for an
aperiodic DFA.  \Cref{lem:cycle-criterion} then gives the criterion we use
to verify aperiodicity in the proof of
\cref{lem:aperiodic-block-representation}.

\Restate{lemma}{\aperiodicevaluationlemma}

\begin{proof}[Proof of \Cref{lem:aperiodic-evaluation}]
For fixed states $s,t\in H$, the language of words taking $s$ to $t$
has an aperiodic syntactic monoid, since it is a quotient of the transition
monoid of $\mathcal B$.  By \citet{barrington1992regular}, this
language belongs to $\AC^0$.  Evaluate these constantly many languages in
parallel and select the result for the input start state $s$.  Applying this
construction to every prefix increases the circuit size by at most a factor
of $n$ and preserves constant depth.
\end{proof}

\begin{lemma}
\label{lem:cycle-criterion}
A \textbf{nontrivial cycle} of a map is a directed cycle of length at least two.
Let $g:H\to H$ be a self-map of a finite set.  Then $g^k=g^{k+1}$ for some
$k\ge1$ if and only if $g$ has no nontrivial cycle.
\end{lemma}

\begin{proof}
If $g$ contains a nontrivial cycle, then $g^m\neq g^{m+1}$ for every $m\ge1$,
since a point on the cycle has distinct images under the two maps.
Conversely, if every cycle of $g$ is a fixed point, then every orbit reaches
a fixed point within $|H|$ steps, so $g^{|H|}=g^{|H|+1}$.  Consequently a
finite transformation monoid is aperiodic if and only if none of its elements
has a nontrivial cycle.
\end{proof}

We now prove \cref{lem:aperiodic-block-representation}.  The construction
treats terminal and transient components separately while preserving the
block-transition counts under projection.

\Restate{lemma}{\aperiodicblocklemma}

\begin{proof}
Define the transition-count matrix $\mathbf{N}(q,r)\coloneqq
|\{a\in\bits:\delta(q,a)=r\}|$, with powers taken over the integers, so that
$\mathbf{N}^b(q,r)=|\{w\in\bits^b:\delta^*(q,w)=r\}|$.

\paragraph{The idempotent support.}
Let $\mathbf{P}_{\mathrm{bool}}(q,r)\coloneqq\ind[\mathbf{N}(q,r)>0]$, multiplied over the
Boolean semiring, so that $\mathbf{P}_{\mathrm{bool}}^j(q,r)=1$ exactly when some word
of length $j$ leads from $q$ to $r$.  Since Boolean matrices form a finite
monoid under Boolean multiplication, there is $a\ge1$ with
$\mathbf{P}_{\mathrm{aper}}\coloneqq \mathbf{P}_{\mathrm{bool}}^a$ idempotent.  We view it
as a directed graph on $Q$, whose strongly connected components form an
acyclic condensation graph.  A component is \textbf{terminal} if no edge
leaves it, and \textbf{transient} otherwise.  A walk that leaves a transient
component never returns to it, because the condensation graph is acyclic.

Fix the block length $b\coloneqq ac$, where $c$
is a positive integer chosen large enough at the end of the proof.

\paragraph{Terminal components.}
Let $R=\{t_1,\ldots,t_k\}$ be a terminal component of the graph.  In
$\mathcal B$ this component corresponds to $2k$ hidden states,
$H_R\coloneqq\{t_1^-,\ldots,t_k^-,t_1^+,\ldots,t_k^+\}$, ordered as
$t_1^-<\cdots<t_k^-<t_1^+<\cdots<t_k^+$.  Write
$h_1<\cdots<h_{2k}$ for this order and let $\phi(t_i^\pm)=t_i$.

Define the matrix $\mathbf{N}_{\mathrm{hid}}:H_R\times H_R\to\mathbb Z_{\ge0}$ by
\begin{equation}
  \mathbf{N}_{\mathrm{hid}}(h_j,t_i^-)
  \coloneqq
  \Bigl\lfloor
    \tfrac{2k+1-j}{2k+1}\,\mathbf{N}^b\bigl(\phi(h_j),t_i\bigr)
  \Bigr\rfloor,
  \qquad
  \mathbf{N}_{\mathrm{hid}}(h_j,t_i^+)
  \coloneqq
  \Bigl\lceil
    \tfrac{j}{2k+1}\,\mathbf{N}^b\bigl(\phi(h_j),t_i\bigr)
  \Bigr\rceil
  \label{eq:Nhid-def}
\end{equation}
for $1\le j\le 2k$ and $1\le i\le k$. 

The two entries over a state $t_i$ sum to $\mathbf{N}^b(\phi(h_j),t_i)$, and block
transitions from $R$ remain in $R$, i.e., every word $w\in\bits^b$ maps a
hidden state of $H_R$ into $H_R$, so every row $h\in H_R$ sums to
\begin{equation}
  \sum_{h'\in H_R}\mathbf{N}_{\mathrm{hid}}(h,h')
  =
  \sum_{t\in R}\mathbf{N}^b\bigl(\phi(h),t\bigr)
  =
  2^b.
  \label{eq:row-sum}
\end{equation}

Write $G_h(x)\coloneqq\sum_{h'\le x}\mathbf{N}_{\mathrm{hid}}(h,h')$ for the
cumulative count of a row $h$, with $G_h(h_0)\coloneqq0$.  Order $\bits^b$
lexicographically, and let $\rho(w)$ be the rank of $w$.
For $h\in H_R$ define $\tau(h,w)\coloneqq h_j$ when
$G_h(h_{j-1})\le\rho(w)<G_h(h_j)$.  By \Cref{eq:row-sum} the intervals
$[G_h(h_{j-1}),G_h(h_j))$ partition the ranks
$\{0,1,\dots,2^b-1\}$, so $\tau$ is well defined on all of $\bits^b$.

For every $h\in H_R$ and $t_i\in R$, the number of blocks whose hidden
destination projects to $t_i$ is
\begin{equation*}
  |\{w:\phi(\tau(h,w))=t_i\}|
  =\mathbf{N}_{\mathrm{hid}}(h,t_i^-)+\mathbf{N}_{\mathrm{hid}}(h,t_i^+)
  =\mathbf{N}^b(\phi(h),t_i).
\end{equation*}
This equals the number of blocks $v$ with $\delta^*(\phi(h),v)=t_i$.
Choose a bijection between these two sets for each $t_i$.  Their unions
partition $\bits^b$ on both sides, so the combined map is a bijection
$\pi_h:\bits^b\to\bits^b$ satisfying \Cref{eq:block-projection}.

We now show that on the hidden states $H_R$ no composition of the maps
$\tau(\cdot,w)$ has a
nontrivial cycle.  To this end we show that $\mathbf{N}_{\mathrm{hid}}$ is
order-compatible, that is, that for adjacent hidden states $h_j<h_{j+1}$ and every
prefix $x$ of the chain $H_R$, the cumulative count satisfies
$G_{h_j}(x)\ge G_{h_{j+1}}(x)$.  Order compatibility makes every
$\tau(\cdot,w)$ order-preserving on $H_R$, and an order-preserving map has
no nontrivial cycle.

For a prefix that ends at $t_r^-$ with
$1\le r\le k$, \Cref{eq:Nhid-def} gives
\begin{equation}
  G_{h_j}(t_r^-)-G_{h_{j+1}}(t_r^-)
  =
  \sum_{i=1}^{r}\Bigl[
    \tfrac{2k+1-j}{2k+1}\mathbf{N}^b\bigl(\phi(h_j),t_i\bigr)
    -
    \tfrac{2k-j}{2k+1}\mathbf{N}^b\bigl(\phi(h_{j+1}),t_i\bigr)
  \Bigr]
  + O(k),
  \label{eq:cut-lower}
\end{equation}
where the error term comes from the rounding of \Cref{eq:Nhid-def}.
For a prefix ending at $t_r^+$ with
$1\le r<k$, the row sums $G_h(t_k^+)=2^b$ reduce the corresponding
difference to $\sum_{i>r}\bigl[\mathbf{N}_{\mathrm{hid}}(h_{j+1},t_i^+)-
\mathbf{N}_{\mathrm{hid}}(h_j,t_i^+)\bigr]$, so that
\begin{equation}
  G_{h_j}(t_r^+)-G_{h_{j+1}}(t_r^+)
  =
  \sum_{i=r+1}^{k}\Bigl[
    \tfrac{j+1}{2k+1}\mathbf{N}^b\bigl(\phi(h_{j+1}),t_i\bigr)
    -
    \tfrac{j}{2k+1}\mathbf{N}^b\bigl(\phi(h_j),t_i\bigr)
  \Bigr]
  + O(k).
  \label{eq:cut-upper}
\end{equation}
Idempotency of $\mathbf{P}_{\mathrm{aper}}$ makes $q$ and $r$ mutually reachable,
so $\mathbf{N}^a(q,r)\ge1$ for all $q,r\in R$.  The matrix $\mathbf{N}^a/2^a$ restricted to
$R$ therefore has all positive entries and forms the transition matrix of an
irreducible and aperiodic Markov chain on $R$.  It converges to a stationary
distribution $\pi_R$ that is positive on every state of $R$
\citep[Theorem~4.9]{levin2017markov}.

Since
$\mathbf{N}^b/2^b=(\mathbf{N}^a/2^a)^c$ converges entrywise to $\pi_R$, the main terms of
\Cref{eq:cut-lower} and \Cref{eq:cut-upper}, divided by $2^b$, satisfy
\begin{equation}
  \begin{aligned}
    \frac{G_{h_j}(t_r^-)-G_{h_{j+1}}(t_r^-)}{2^b}
    &\longrightarrow
    \frac{1}{2k+1}\sum_{i=1}^{r}\pi_R(t_i)>0,\\
    \frac{G_{h_j}(t_r^+)-G_{h_{j+1}}(t_r^+)}{2^b}
    &\longrightarrow
    \frac{1}{2k+1}\sum_{i=r+1}^{k}\pi_R(t_i)>0
  \end{aligned}
  \label{eq:cut-limits}
\end{equation}
as $c\to\infty$, with $1\le r\le k$ in the first line and $1\le r<k$
in the second.  At the full prefix $t_k^+$, both cumulative counts equal
$2^b$.  Since only finitely many prefixes are involved, some
positive integer $c_R$ satisfies $G_{h_j}(x)\ge G_{h_{j+1}}(x)$ for every
adjacent pair and every prefix $x$, once $c\ge c_R$.

Order compatibility gives $G_{h_j}\ge G_{h_{j+1}}$ pointwise, so
$G_{h_j}(h_\ell)\ge G_{h_{j+1}}(h_\ell)$ for every $\ell$.  If
$\tau(h_{j+1},w)=h_\ell$, then
$\rho(w)<G_{h_{j+1}}(h_\ell)\le G_{h_j}(h_\ell)$, hence
$\rho(w)<G_{h_j}(h_\ell)$ and therefore $\tau(h_j,w)\le h_\ell$.  Thus
$\tau(h_j,w)\le\tau(h_{j+1},w)$ for every $w\in\bits^b$, so every composition
of the maps $\tau(\cdot,w)$ preserves the order $h_1<\cdots<h_{2k}$ on
$H_R$.  An order-preserving self-map $g$ of a finite chain has no nontrivial
cycle: if $z$ is the least element of such a cycle and $z'$ its
predecessor in the cycle, then $z'>z$ and $z=g(z')\ge g(z)$, while
$g(z)\neq z$ would give $g(z)>z$, a contradiction.

\paragraph{Transient components.}
Let $C$ be a transient component of the graph.  In $\mathcal B$ this
component corresponds to $|C|$ hidden states
$H_C\coloneqq\{h_q:q\in C\}$, with $\phi(h_q)=q$.  Transience gives
$\sum_{q\in C}\mathbf{N}^{b}(q,C)/2^{b}\to0$ as $c\to\infty$, so there is a positive
integer $c_C$ such that for every $c\ge c_C$ the internal mass satisfies
$S_C\coloneqq\sum_{q,t\in C}\mathbf{N}^b(q,t)<2^b$.

For $q\in C$ put $W_q\coloneqq\{w\in\bits^b:\delta^*(q,w)\in C\}$, so that
$|W_q|=\sum_{t\in C}\mathbf{N}^b(q,t)$ and $\sum_{q\in C}|W_q|=S_C<2^b$.  Choose
sets $S_q\subseteq\bits^b$ with $|S_q|=|W_q|$, one for each $q\in C$, that
are pairwise disjoint across distinct $q$, and a bijection $\pi_{h_q}$ of
$\bits^b$ with $\pi_{h_q}(S_q)=W_q$.  Define
\begin{equation*}
  \tau(h_q,w)\coloneqq
  \begin{cases}
    t^+ & \text{if }\delta^*(q,\pi_{h_q}(w))=t\text{ for a terminal }t,\\
    h_t & \text{if }\delta^*(q,\pi_{h_q}(w))=t\text{ for a transient }t.
  \end{cases}
\end{equation*}
Then $\phi(\tau(h_q,w))=\delta^*(q,\pi_{h_q}(w))$ for every $w$, which is
\Cref{eq:block-projection}, and
\begin{equation}
  \tau(h_q,w)\in H_C
  \quad\Longleftrightarrow\quad
  \delta^*\bigl(q,\pi_{h_q}(w)\bigr)\in C
  \quad\Longleftrightarrow\quad
  w\in S_q.
  \label{eq:stay-in-C}
\end{equation}

We claim that if a composition
$g=\tau(\cdot,w_m)\circ\cdots\circ\tau(\cdot,w_1)$ maps some hidden state
$x_0\in H_C$
into $H_C$, then the walk $x_0,\ldots,x_m$ with
$x_i\coloneqq\tau(x_{i-1},w_i)$ is determined by $(w_1,\ldots,w_m)$.  Since a walk in $Q$ that leaves the component $C$ never
returns, the whole walk $\phi(x_0),\ldots,\phi(x_m)$ lies in $C$.  For a
block $w$, at most one pair $(h_q,h_t)$ of states of $H_C$ satisfies
$\tau(h_q,w)=h_t$.  Indeed, by \Cref{eq:stay-in-C} the target of
$\tau(h_q,w)$ lies in $H_C$ only when $w\in S_q$, and the sets $S_q$ are
disjoint across distinct $q$, so at most one $q$ qualifies, and
$\tau(h_q,w)$ is then a single state.  Hence each step $(x_{i-1},x_i)$ of
the walk is the unique pair for the word $w_i$, and $x_0$, along with the
whole walk, is determined by $(w_1,\ldots,w_m)$.  So at most one hidden
state of
$H_C$ has its image in $H_C$ under $g$.  In particular, $g$ has no nontrivial
cycle in $H_C$, since the states of such a cycle are distinct and each of
them maps to another state of $H_C$.

\paragraph{Aperiodicity.}
There are finitely many components, so fix $c$ large enough that $c\ge c_R$
and $c\ge c_C$ for all of them, and let $b\coloneqq ac$.  A nontrivial cycle
of a composition of the maps $\tau(\cdot,w)$ must lie entirely inside one
component of the acyclic condensation graph.  On every component we have
shown that no composition of these maps has a nontrivial cycle inside it.
Hence no composition has a nontrivial cycle, and by
\Cref{lem:cycle-criterion} the monoid generated by the maps
$\tau(\cdot,w)$ is aperiodic.
\end{proof}

\subsection{DFA run sampling}
\label{app:dfa-run-sampling}

We prove \cref{thm:dfa-run} by combining the block representation of
\cref{lem:aperiodic-block-representation} with the parallel evaluation in
\cref{lem:aperiodic-evaluation}.  \Aref{alg:samplepath} computes the hidden
boundary states and decodes the blocks using the corresponding bijections.
The resulting sampler is the circuit used in the second round of
\cref{thm:revision-upper}.

\Restate{proposition}{\dfaruntheorem}

\begin{proof}[Proof of \Cref{thm:dfa-run}]
Apply \Cref{lem:aperiodic-block-representation} with its block length $b$,
write $n=bm+r$ with $0\le r<b$, and fix a state
$\iota(q)\in\phi^{-1}(q)$ for every $q\in Q$.  The sampler is
\Aref{alg:samplepath}.  The algorithm first draws $n$ fair bits and
partitions them into $m$ hidden blocks $u_1,\ldots,u_m\in\bits^b$ and a
tail $v\in\bits^r$.  It then computes, in parallel for every
$j\ge1$, the hidden state $h_j\coloneqq\tau^*(\iota(q_0),u_1\cdots u_j)$
that the aperiodic hidden DFA $\mathcal B$ reaches after the first $j$ blocks.
Given these states, each hidden block is decoded independently.  The
bijection $\pi_{h_{j-1}}$ projects $u_j$ to the block $w_j$,
and running $\delta$ on $w_j$ from the boundary state
$y_{(j-1)b}=\phi(h_{j-1})$ fills the remaining positions.  The tail is
passed through unchanged, and $\delta$ advances the trajectory through it.
The output is the word $w_1\cdots w_m v$ together
with the state trajectory $(y_0,y_1,\ldots,y_n)$.

\begin{algorithm}[ht]
\caption{Sampling a DFA run}
\label{alg:samplepath}
\begin{algorithmic}[1]
\State \textbf{Input:} blocks $u_1,\ldots,u_m\in\bits^b$ and
  tail $v=(v_1,\ldots,v_r)\in\bits^r$
\State $h_0\gets\iota(q_0)$ \quad $y_0\gets q_0$
\ForAll{$j=1,\ldots,m$ \textbf{in parallel}}
  \State $h_j\gets\tau(\cdot,u_j)\circ\cdots\circ\tau(\cdot,u_1)(h_0)$
\EndFor
\ForAll{$j=1,\ldots,m$ \textbf{in parallel}}
  \State $y_{(j-1)b}\gets\phi(h_{j-1})$ \quad
    $w_j\gets\pi_{h_{j-1}}(u_j)$ \Comment{projected block}
  \For{$i=1,\ldots,b$}
    \State $y_{(j-1)b+i}\gets\delta\bigl(y_{(j-1)b+i-1},\,w_{j,i}\bigr)$
  \EndFor
\EndFor
\For{$i=1,\ldots,r$}
  \State $y_{bm+i}\gets\delta(y_{bm+i-1},v_i)$
\EndFor
\State \Return $w_1\cdots w_m v$ and
  $(y_0,y_1,\ldots,y_n)$
\end{algorithmic}
\end{algorithm}

\emph{Correctness.}  Given the projected blocks, the source blocks are
uniquely recovered from $h_0$ by
$u_j=\pi_{h_{j-1}}^{-1}(w_j)$ and $h_j=\tau(h_{j-1},u_j)$.
The tail is unchanged.  Thus the map from the $n$ fair bits to the output
word is a bijection of $\bits^n$, so the word is jointly uniform.
Equation~\eqref{eq:block-projection} makes the boundary states of
consecutive blocks agree, and each block and the tail follow $\delta$.
The output is therefore the complete run on a uniform word.  When $m=0$,
the construction consists only of the tail lookup from $q_0$.

\emph{Complexity.}  The sampler uses exactly $n$ fair bits, one per input
bit.  The hidden states $h_j=\tau^*(h_0,u_1\cdots u_j)$ are prefix states of
the aperiodic hidden DFA $\mathcal B$, so by \cref{lem:aperiodic-evaluation} they
are computable in $\AC^0$.  The block-boundary states are $\phi(h_j)$.
The bijections $\pi_h$, the projection $\phi$, the map $\iota$, and the
transition function $\delta$ are constant-size tables, so the blocks and
tail are decoded in parallel.  Thus the sampler is randomized-$\AC^0$.

Finally, no sampler can use fewer than $n$ fair bits: the run determines the
input word $X$, whose entropy is $n$, while the output of a sampler with
$r$ fair bits has entropy at most $r$.
\end{proof}

\Restate{theorem}{\revisionuppertheorem}

\begin{proof}[Proof of \Cref{thm:revision-upper}]
Let $\mathcal A=(Q,\bits,\delta,q_0,F)$ recognize $L$, and let $(C_n)_{n\geq1}$
be the circuit family given by \Cref{thm:dfa-run}.  We construct $S_n$ from $C_n$.
In the first round, the policy selects the first $n$ positions and their
predictors reveal independent fair bits, which form the random input to
$C_n$.  In the second round, the policy selects all $n+1$ positions.  The
predictors overwrite the first $n$ positions with the word $x$ in the run
produced by $C_n$, and the predictor at the last position outputs
$\ind[y_n\in F]$.  The
predictors compute these outputs deterministically in $\AC^0$, using the
tokens revealed in the first round as the fair-bit inputs to $C_n$.  The
terminal sequence therefore has law $\Pair_{L,n}$.
\end{proof}

\subsection{Four-round sampling with remasking}
\label{app:remasking}

\Cref{thm:remasking-sampler} implements a circuit sampler through
remasking, using mask positions to carry the intermediate information
between rounds.  Applying it to the DFA run sampler of \cref{thm:dfa-run}
gives the four-round bound in \cref{thm:remasking-pair}.

\begin{theorem}
\label{thm:remasking-pair}
For every binary regular language $L$, there is a DLM family with remasking
that samples $\Pair_{L,n}$ exactly in four rounds using three binary CoT
positions.
\end{theorem}

\begin{lemma}
\label{thm:remasking-sampler}
Use the remasking model of \Cref{thm:remasking-pair}. In each round,
the policy selects revealed positions to remask and masked positions to decode.
All choices and predictor outputs depend on the sequence at the start of
the round, and updates occur simultaneously. The policy and predictors
satisfy the circuit restrictions in \Cref{sec:dlm-model}.
Let $(G_n)$ be an $\AC^0$ circuit family mapping $r_n$ bits to $m_n$ bits.
The distribution $G_n(U)$, where $U\sim\Unif(\bits^{r_n})$, can be sampled
by a DLM with remasking in four rounds using
$\max\{0,r_n-m_n\}+3$ CoT positions.
\end{lemma}

\begin{proof}
Use $\max\{0,r_n-m_n\}$ CoT positions together with the output positions
to hold the seed, and reserve three further CoT positions as phase markers.
In round one, sample $r_n$ independent fair bits in predetermined positions
and fill any remaining non-marker positions with zeros.  In round two,
compute $Y=G_n(U)$ and remask precisely the output positions with $Y_i=0$.
The output mask pattern now determines $Y$.  In round three, fill the masked
output positions with zeros and remask all previously revealed output
positions.  In round four, fill the masked output positions with ones.
The output is $Y$.

Reveal one phase marker as zero in each of the first three rounds and leave
revealed markers unchanged.  Their mask pattern distinguishes the four
rounds using only the current sequence.  All positions are revealed at
termination.  The policy evaluates $G_n$ only in round two, and the
predictors only sample fair bits or emit constants, so both satisfy the
required circuit bounds.
\end{proof}

\begin{proof}[Proof of \Cref{thm:remasking-pair}]
Apply \Cref{thm:remasking-sampler} to the DFA-run sampler followed by the
acceptance-bit map in \Cref{thm:revision-upper}. It uses $r_n=n$ fair bits
and outputs $m_n=n+1$ bits, so three CoT positions suffice.
\end{proof}

\begin{corollary}
\label{cor:remasking-regular}
For every binary regular language $L$, a DLM with remasking samples
$\Pair_{L,n}$ in four rounds using three CoT positions.  For every
$0<\epsilon\le1/2$, a DLM with remasking $\epsilon$-approximately samples
$\Word_{L,n}$ in four rounds using
$O_L(\log(1/\epsilon))$ CoT positions, with circuit size
$\poly_L(n,1/\epsilon)$ and depth $O_L(1)$.
\end{corollary}

\begin{proof}
Apply \Cref{thm:remasking-sampler} to the deterministic maps evaluated in
the second round of the constructions for
\Cref{thm:revision-upper,thm:two-round-approximate}.  Their seed lengths are
$n$ and $n+O_L(\log(1/\epsilon))$, respectively.  The simulation preserves
their output distributions.
\end{proof}

\section{Sampling without Revision}
\label{app:no-revision-proofs}

\subsection{Circuit lower-bound tools}
\label{app:circuit-lower-bounds}

For $z\in\bits^n$ and $q\ge2$, write
$\mathrm{MOD}_q(z)\coloneqq\ind[\sum_i z_i\equiv0\pmod q]$.

\begin{lemma}
\label{lem:modular-depth}
Fix $q\ge2$.  Let $(C_n)_{n\ge1}$ be a polynomial-size family of
circuits with unbounded-fan-in AND gates and NOT gates such that $C_n$ computes
$\mathrm{MOD}_q$ on $n$ bits.  Then, for every sufficiently large $n$,
\begin{equation*}
  \operatorname{depth}(C_n)
  =\Omega\!\left(\frac{\log n}{\log\log n}\right).
\end{equation*}
\end{lemma}

\begin{proof}
For a symmetric Boolean function $f$ on $n$ bits, let
$s(f)=(s_0,\ldots,s_n)$ be its spectrum, where $s_i$ is the value of $f$
on inputs of Hamming weight $i$.  Its boundary $b(f)$ is the smallest
value such that
$s_{\lfloor b(f)\rfloor}=\cdots=s_{\lfloor n-b(f)\rfloor}$.
With this definition, the bound stated in
\citet[Chapter~3, Sections~1 and~3.3]{husfeldt1997dynamic}
implies that any size-$S$, depth-$d$, unbounded-fan-in Boolean circuit
computing $f$ satisfies
\begin{equation*}
  d=\Omega\!\left(\frac{\log b(f)}{\log\log S}\right).
\end{equation*}
For $f=\mathrm{MOD}_q$, the spectrum is
$s_i=\ind[i\equiv0\pmod q]$.  Every constant run in this spectrum has
length at most $q-1$.  Hence its central constant segment has at most
$q-1$ entries, which gives $b(f)=\Theta(n)$ for fixed $q$.
Finally, the polynomial-size assumption gives $S=n^{O(1)}$, and the
claimed bound follows.
\end{proof}

\begin{lemma}
\label{lem:modular-reduction}
Let $L$ be a binary regular language outside $\AC^0$.  Then there are an
integer $\ell\ge1$, a modulus $q\ge2$, a block substitution $h$ that
replaces every bit of $z\in\bits^m$ by one of two fixed words of length
$\ell$, and $t=O_L(1)$ pairs $(a_j,b_j)\in\bits^*\times\bits^*$ with signs
$\sigma_j\in\bits$, such that for every $z\in\bits^m$,
\begin{equation}
  \mathrm{MOD}_q(z)=1
  \quad\Longleftrightarrow\quad
  f_L\bigl(a_jh(z)b_j\bigr)=\sigma_j
  \ \text{for every } j\in[t],
  \label{eq:context-tests}
\end{equation}
where $|h(z)|=\ell m$.
\end{lemma}

\begin{proof}
Let $\mu:\bits^*\to M$ be the syntactic morphism of $L$, so that
$\mu(s)=\mu(s')$ holds exactly when $a s b\in L\iff a s' b\in L$ for all
contexts $(a,b)$.  The stable-image characterization of
\citet{barrington1992regular} implies that the stable image of $\mu$ is not
aperiodic.  It therefore contains a nontrivial cyclic subgroup with identity
$e$ and a generator $g$ of order $q\ge2$.  Choose a stability index $\ell$
for $\mu$.  Both $e$ and $g$ lie in $\mu(\bits^{\ell})$, so fix words
$v,u\in\bits^{\ell}$ with $\mu(v)=e$ and $\mu(u)=g$, and
let $h(z)$ replace each $0$ by $v$ and each $1$ by $u$.  Since the subgroup
is cyclic and commutative, $\mu(h(z))=g^{|z|_1}$, so $\mu(h(z))=e$ exactly
when $\mathrm{MOD}_q(z)=1$.

It remains to test the syntactic class of $e$.  For every monoid element
$r\neq e$, syntactic distinctness provides a context $(a_r,b_r)$ that
distinguishes $r$ from $e$.  Let $\sigma_r$ be the membership value of the
$e$ class in this context.  These $|M|-1=O_L(1)$ tests give, for every
$s\in\bits^*$,
\begin{equation*}
  \mu(s)=e
  \quad\Longleftrightarrow\quad
  f_L(a_r s b_r)=\sigma_r
  \ \text{for every }r\neq e.
\end{equation*}
The forward direction follows from syntactic equivalence.  For the backward
direction, use the test indexed by $r=\mu(s)$.  Substituting $s=h(z)$ proves
the claim.
\end{proof}

\begin{lemma}
\label{lem:regular-language-depth}
Let $L$ be a binary regular language outside $\AC^0$.  If a polynomial-size
family $C_m$ with unbounded-fan-in AND gates and NOT gates computes $f_L$, then
\begin{equation*}
  \max_{0\leq m\leq n}\operatorname{depth}(C_m)
  =\Omega\!\left(\frac{\log n}{\log\log n}\right).
\end{equation*}
\end{lemma}

\begin{proof}
Apply \Cref{lem:modular-reduction}.  On input $z\in\bits^m$, substitute the
literals forming $a_jh(z)b_j$ into $C_{\ell m+|a_j|+|b_j|}$, complement its
output when $\sigma_j=0$, and take the conjunction over $j\in[t]$.  The
result is a polynomial-size circuit for $\mathrm{MOD}_q$ whose depth is
\begin{equation*}
  \max_{\delta\in\Delta}
  \operatorname{depth}(C_{\ell m+\delta})+O_L(1),
  \qquad
  \Delta\coloneqq\{|a_j|+|b_j|:j\in[t]\}.
\end{equation*}
The conclusion follows from \Cref{lem:modular-depth} after rescaling the
input length by the constant $\ell$ and absorbing the finite offsets.
\end{proof}

\begin{lemma}
\label{lem:criticality}
Let $C$ belong to an $\AC^0$ circuit family and have $m$ input bits and
depth at most a fixed $D\ge2$.  Suppose that
$C^{-1}(1)\subseteq\mathrm{MOD}_q^{-1}(1)$ for a fixed modulus $q\ge2$.
Then
\begin{equation}
  \Pr\bigl[C(U)=1\bigr]
  \le
  2^{-\Omega_D\left(m/(\log m)^{D-1}\right)}.
  \label{eq:criticality}
\end{equation}
The implicit constant may also depend on the polynomial size exponent.
\end{lemma}

\begin{proof}
Let $S$ be the size of $C$.
By \citet[Theorem~6.1]{rossman2017criticality}, $C$ is
$p$-critical for $p=1/(c_D(\log(2+S))^{D-1})$.
The theorem excludes NOT gates from its depth count, so its depth parameter
is at most $D$.  Proposition 5.2 of the
same work gives a decision tree $T$ computing $C$ with
$O(2^{(1-p)m})$ leaves.

Every accepting leaf of $T$ fixes all input bits.  Otherwise, flipping an
unqueried bit would preserve acceptance while changing the Hamming weight
by $1$ or $-1$, contradicting
$C^{-1}(1)\subseteq\mathrm{MOD}_q^{-1}(1)$.  Hence
\begin{equation*}
  \Pr[C(U)=1]
  \le \frac{O(2^{(1-p)m})}{2^m}
  =2^{-\Omega_D(m/(\log m)^{D-1})}.
\end{equation*}
\end{proof}

\begin{lemma}
\label{lem:regular-language-cover}
Let $L$ be a binary regular language outside $\AC^0$ and let
$k:\mathbb N_{\geq1}\to\mathbb N$.  Suppose that for every $n\geq1$ and
$b\in\bits^{k(n)}$, there is a circuit with unbounded-fan-in AND gates and NOT gates
$T_b$ with input $z=(x,c)\in\bits^{n+1}$, size polynomial in $n+k(n)$, and
depth at most a constant $d$.  Suppose also that
\begin{equation}
  f_L(x)=c
  \quad\Longleftrightarrow\quad
  T_b(x,c)=1
  \ \text{for some }b\in\bits^{k(n)}.
  \label{eq:cot-cover}
\end{equation}
Define
\begin{equation*}
  K(n)\coloneqq\max_{1\leq r\leq n}k(r).
\end{equation*}
Then there is a constant $C>0$ such that
\begin{equation*}
  K(n)=\Omega\!\left(\frac{n}{(\log n)^C}\right).
\end{equation*}
\end{lemma}

\begin{proof}
Let $z\in\bits^m$, so $m=|z|$.  Apply \Cref{lem:modular-reduction}, which
provides a block length $\ell$, the block substitution $h$, the modulus $q$,
and $t=O_L(1)$ context tests
$(a_j,b_j,\sigma_j)$ with
$\mathrm{MOD}_q(z)=1\iff f_L(a_jh(z)b_j)=\sigma_j$ for all $j$.
Each input bit is replaced by a word of length $\ell$, so
$|h(z)|=\ell m$ and $|a_jh(z)b_j|=\ell m+|a_j|+|b_j|$.  Choose one transcript
$y_j\in\bits^{k(\ell m+|a_j|+|b_j|)}$ per context test and define
\begin{equation*}
  G_{(y_1,\ldots,y_t)}(z)
  \;\coloneqq\;
  \bigwedge_{j\in[t]}
  T_{y_j}\bigl(a_jh(z)b_j,\ \sigma_j\bigr).
\end{equation*}
Let $M\coloneqq\max_j k(\ell m+|a_j|+|b_j|)$, the largest CoT budget among
the finitely many lengths appearing in the context tests.  If $M\ge m$, the
required bound below already holds.  We may therefore assume $M<m$.  Each
$G_{(y_1,\ldots,y_t)}$ is then a polynomial-size circuit in $m$ of depth
$d+O(1)$.  The
bits of $h(z)$ are the literals $z_i$ and $\neg z_i$, and the context bits
are hardwired.  If $G_{(y_1,\ldots,y_t)}(z)=1$, then each $T_{y_j}$ is
satisfied, so $\sigma_j=f_L(a_jh(z)b_j)$ for every $j$ and
\Cref{eq:context-tests} gives $\mathrm{MOD}_q(z)=1$.  Conversely, if
$\mathrm{MOD}_q(z)=1$, every context test holds, and \Cref{eq:cot-cover}
provides a transcript $y_j$ whose circuit accepts the corresponding
correctly labeled word.  Hence at most $2^{tM}$ circuits of depth $d+O(1)$
form a one-sided cover of $\mathrm{MOD}_q^{-1}(1)$.

By \Cref{lem:criticality}, each circuit in this cover accepts at most
$2^{m-\Omega_D(m/(\log m)^{D-1})}$ inputs, where $D=d+O(1)$.  On the other
hand, $\mathrm{MOD}_q$ has at least $\beta_q2^m$ positive instances for a
constant $\beta_q>0$ and all sufficiently large $m$.  The union bound gives
\begin{equation*}
  \beta_q2^m
  \leq
  2^{tM}\,2^{m-\Omega_D(m/(\log m)^{D-1})}.
\end{equation*}
Taking base-two logarithms and using that $t$ is constant yields
\begin{equation*}
  M
  \;\ge\;
  c_L\frac{m}{(\log m)^{\,d+O_L(1)}},
\end{equation*}
where $M$ is the maximum of $k$ over the lengths $\ell m+\delta$ for
$\delta\in\Delta_L\coloneqq\{|a_j|+|b_j|\}$.  For every sufficiently large
$n$, choose $m=\lfloor(n-\max\Delta_L)/\ell\rfloor$.  These lengths are all
at most $n$, so $K(n)\geq M$, while $m=\Theta_L(n)$.  Absorbing the constant
rescaling and the fixed exponent into the asymptotic notation and $C$ proves
the claim.
\end{proof}

\subsection{Tight round complexity}
\label{app:no-revision-construction}

\Restate{theorem}{\norevisionlowertheorem}

\begin{proof}
For a constant CoT budget, the circuits in
\Cref{thm:sampling-to-cover} can be combined into a polynomial-size Boolean
circuit family of depth $O(D_n)$ recognizing $L$.  Applying the regular-language
depth lower bound (\Cref{lem:regular-language-depth}) yields the claimed
round lower bound.
\end{proof}

\Restate{theorem}{\norevisionuppertheorem}

\begin{proof}
% No need to polish
Fix a DFA $\mathcal A=(Q,\bits,\delta,q_0,F)$ recognizing $L$, and use
the transformations $T_u$ of \Cref{eq:transition-monoid}.  With
$A\coloneqq\{T_u:\delta^*(q_0,u)\in F\}$ we have
$f_L(x)=\ind[T_x\in A]$.  Enumerate $M_{\mathcal A}=\{a_1,\ldots,a_K\}$;
$K$ is a constant depending only on $L$.

\paragraph{Layout.}
Let $B\coloneqq\lceil\log n\rceil$.  Add a unary super-root $r_\star$ whose
unique child is the root $r$ of an ordered $B$-ary tree.  For every edge
$v\to c$, the local word $x^v$ of the parent contains a marker slot
$m_c=(q^c_1,\ldots,q^c_K)$ of $K$ ordinary input positions.  The remaining
positions are placed in leaf words of length $O(BK)$.  The local words
partition the first $n$ positions and appear in preorder, so the word of the
subtree rooted at $v$ is $x^v$ followed by its child subtrees in order.  A
balanced recursive partition gives height
$h=O(\log_B n)=O(\log n/\log\log n)$.  The finitely many smaller lengths are
handled directly.

\paragraph{Subtree summaries.}
For a node $v$ with ordered children $c_1,\ldots,c_d$, define
\begin{equation}
  \sigma(v)\coloneqq\tau(c_d)\circ\cdots\circ\tau(c_1),
  \qquad
  \tau(v)\coloneqq\sigma(v)\circ T_{x^v},
  \label{eq:tree-summary}
\end{equation}
where the empty composition is the identity of $M_{\mathcal A}$.  Thus $\tau(v)$
is the monoid value of the whole subtree rooted at $v$.  The slot $m_v$ in
$v$'s parent stores $\sigma(v)=a_j$ by the one-mask convention
\begin{equation*}
  q^v_j=\mask,
  \qquad
  q^v_{\ell}\neq\mask\quad\text{for every }\ell\neq j.
\end{equation*}
The slot lies outside $v$'s subtree.  Its sampled bits therefore belong to
the parent's local word rather than to the summary it currently stores.

\begin{figure}[H]
  \centering
  \includegraphics[width=0.9\textwidth]{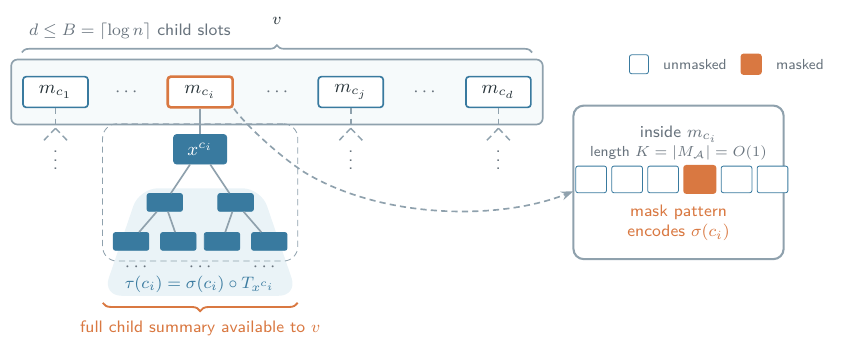}
  \caption{One aggregation step in the no-revision construction.  For a child
  $c_i$ of $v$, the one-mask pattern in $m_{c_i}$ encodes $\sigma(c_i)$, while the
  visible local word $x^{c_i}$ and \Cref{eq:tree-summary} determine the full
  child summary $\tau(c_i)$.}
  \label{fig:no-revision-mask-tree}
\end{figure}

\paragraph{Rounds.}
Initially, every leaf is ready.  More generally, a node $v$ is ready when
each $x^{c_i}$ is visible and each $m_{c_i}$ has one mask.  The policy decodes
$\sigma(c_i)$ from that mask, obtains $\tau(c_i)$ from
\Cref{eq:tree-summary}, and computes $\sigma(v)$.  In the same round it
creates the one-mask pattern for $\sigma(v)$ in $m_v$, reveals the remaining
mask in every $m_{c_i}$, and reveals any leaf positions in $x^v$.  All newly
revealed input positions are sampled as independent fair bits.  After the
round, $x^v$ is visible and $m_v$ encodes $\sigma(v)$, which is the same
invariant required by $v$'s parent.

The computation at a node is in $\AC^0$.  Each local word has
$O(BK)=O(\log n)$ bits, so its monoid value is obtained by a polynomial-size
table lookup.  The product of at most $B$ child summaries uses a second table
with $|M_{\mathcal A}|^B=n^{O(1)}$ entries.  All ready nodes at one level are
processed in parallel.  The readiness rule depends only on the current mask
pattern, so the policy does not need the round index.  After $h$ rounds, the
ordinary root $r$ has been processed.  Its local word $x^r$ is visible, and
the unique slot $m_r$ in the unary super-root has one mask and encodes
$\sigma(r)$.  Hence the current sequence determines $\tau(r)$.

\paragraph{Terminal rounds.}
Let $U$ be the hidden bit in $m_r$, let $m_r(u)$ denote its completion by
$u\in\bits$, and define
\begin{equation*}
  g(u)
  \coloneqq
  \ind\bigl[\tau(r)\circ T_{m_r(u)}\in A\bigr].
\end{equation*}
This composition respects the input order because the super-root slot precedes
its unique child subtree.  Round $h+1$ samples the label $Y$ according to
\begin{equation}
  \Pr\bigl[Y=1\mid \text{current sequence}\bigr]
  =
  \tfrac12\sum_{u\in\bits}g(u)
  \in\{0,\tfrac12,1\},
  \label{eq:label-marginal}
\end{equation}
and round $h+2$ reveals $U$ from the posterior
$\Pr[U=u\mid Y=b]\propto\tfrac12\ind[g(u)=b]$.  Therefore
\begin{equation*}
  \Pr\bigl[Y=b,U=u\mid\text{current visible bits}\bigr]
  =\tfrac12\ind[g(u)=b].
\end{equation*}
Thus $X$ is uniform on $\bits^n$ and $Y=f_L(X)$.  The output law is
$\Pair_{L,n}$, and the construction uses
$h+2=O(\log n/\log\log n)$ rounds without revision.
% End No need to polish
\end{proof}

\subsection{CoT complexity}
\label{app:cot-proofs}

\label{app:aperiodic-construction}

\Restate{theorem}{\cotlowertheorem}

\begin{proof}[Proof of \Cref{thm:model-cot-lower}]
Apply \Cref{thm:sampling-to-cover}.  The resulting circuits satisfy the
assumptions of \Cref{lem:regular-language-cover}, with $K(n)=K_S(n)$.
The lemma gives a constant $C>0$ such that
\begin{equation*}
  K_S(n)
  =\Omega_S\!\left(\frac{n}{(\log n)^C}\right).
\end{equation*}
Taking $i_S=\lceil C\rceil$ proves the claim.
\end{proof}

\begin{lemma}
\label{lem:controlled-aperiodic-block}
Let $\mathcal A=(Q,\bits,\delta,q_0,F)$ be a DFA with transition monoid
$M_{\mathcal A}$.  Let $\mathbf{P}_{\mathrm{bool}}$ and $a$ be as in the proof of
\Cref{lem:aperiodic-block-representation}, so that
$\mathbf{P}_{\mathrm{bool}}^a$ is idempotent.  Define the set of transformations
realized at positive multiples of this length by
\begin{equation*}
  M_{\mathcal A}^{(a)}
  \coloneqq
  \{T_w: w\in\bits^{ka}\text{ for some }k\geq1\}.
\end{equation*}
There are a block length
$b=ac$ for some constant $c\geq1$, a finite state space $H$, a surjective projection
$\phi:H\to Q$, and a DFA
\begin{equation*}
  \mathcal B=(H,\bits^b\times M_{\mathcal A}^{(a)},\tau)
\end{equation*}
with the following properties:
\begin{enumerate}[label=(\roman*)]
  \item for every $h\in H$ and $g\in M_{\mathcal A}^{(a)}$, there is a bijection
  $\pi_{h,g}:\bits^b\to\bits^b$ such that, for every $u\in\bits^b$,
  \begin{equation}
    \phi\bigl(\tau(h,(u,g))\bigr)
    =\delta^*\bigl(g(\phi(h)),\pi_{h,g}(u)\bigr);
    \label{eq:controlled-block-projection}
  \end{equation}
  \item the transition monoid of $\mathcal B$ is aperiodic.
\end{enumerate}
\end{lemma}

\begin{proof}
Use the notation and hidden states from the proof of
\Cref{lem:aperiodic-block-representation}, and set $b=ac$.  For
$g\in M_{\mathcal A}^{(a)}$, define
\begin{equation*}
  \mathbf R_g(q,r)
  \coloneqq \mathbf{N}^b(g(q),r).
\end{equation*}
Since $g$ is induced by a word of length $ka$,
$\mathbf{P}_{\mathrm{bool}}^{ka}=\mathbf{P}_{\mathrm{aper}}$.  Thus $g$ preserves every
terminal component and cannot move backward in the condensation graph.

On a terminal component $R$, the distribution
$\mathbf R_g(q,\cdot)/2^b$ converges, as $c\to\infty$, to the same stationary
distribution $\pi_R$ as in \Cref{lem:aperiodic-block-representation}; the
limit is independent of $q$ and $g$.  Hence the same ordered-census
construction, with $\mathbf{N}^b(q,r)$ replaced by $\mathbf R_g(q,r)$, is order-compatible
for all sufficiently large $c$.

On a transient component $C$,
\begin{equation*}
  2^{-b}\sum_{q,t\in C}\mathbf R_g(q,t)\longrightarrow0.
\end{equation*}
Hence, for large enough $c$, the internal census is smaller than $2^b$ and
can be assigned disjoint seed sets exactly as in
\Cref{lem:aperiodic-block-representation}.  Because there are only finitely
many components and controls $g$, one value of $c$ works simultaneously for
all of them.  The resulting maps are order-preserving on terminal components
and have at most one internal edge on transient components, so every mixed
composition has no nontrivial cycle.  By \Cref{lem:cycle-criterion}, the
transition monoid of $\mathcal B$ is aperiodic.

Finally, for fixed $h,g,r$, the hidden census and the set
$\{v:\delta^*(g(\phi(h)),v)=r\}$ both have size $\mathbf R_g(\phi(h),r)$.
Matching them in a fixed order for every $r$ gives the bijection
$\pi_{h,g}$ and \Cref{eq:controlled-block-projection}.
\end{proof}

\begin{lemma}
\label{lem:block-preserving-dfa-map}
Let $\mathcal A=(Q,\bits,\delta,q_0,F)$ be a DFA and fix an integer
$i\geq0$.  For every sufficiently large $n$, every $u\in\bits^n$ admits a
decomposition
\begin{equation}
  \begin{aligned}
    u&=A_1U_1\cdots A_mU_mR\in\bits^n,\\
    |U_j|&=O_{\mathcal A}(1),
    &|A_j|&=\Theta_{\mathcal A}((\log n)^i),
    &|R|&=O_{\mathcal A}((\log n)^i+1).
  \end{aligned}
  \label{eq:block-preserving-decomposition}
\end{equation}
when $i\geq1$; for $i=0$, take every $A_j$ to be empty.  There are functions
\begin{equation*}
  f_{n,i}:\bits^n\to\bits^n,
  \qquad
  s_{n,i}:\bits^n\to Q
\end{equation*}
such that:
\begin{enumerate}[label=(\roman*)]
  \item $f_{n,i}$ is a bijection;
  \item $f_{n,i}(u)=A_1V_1\cdots A_mV_mR$ and agrees with $u$ on
  every position in the blocks $A_1,\ldots,A_m$ and in the tail $R$;
  \item $s_{n,i}(u)=\delta^*(q_0,f_{n,i}(u))$.
\end{enumerate}
For every fixed $i$, the families $\{f_{n,i}\}_n$ and $\{s_{n,i}\}_n$ are
computable by $\AC^0$ circuit families.
For $i=0$, this is the all-short-block reparameterization used in
\Cref{thm:dfa-run}.
\end{lemma}

\begin{proof}
The case $i=0$ is the bijection implicit in the proof of
\Cref{thm:dfa-run}: its source blocks are the fair seeds, its image is the
projected input word, and the construction computes the entire DFA run in
$\AC^0$.

Now let $i\geq1$ and apply \Cref{lem:controlled-aperiodic-block}.  Choose
$B$ to be the largest positive multiple of $a$ below $(\log n)^i$.  Then
$B=\Theta((\log n)^i)$ and, for every long block $A_j$,
$g_j\coloneqq T_{A_j}\in M_{\mathcal A}^{(a)}$.

Use the decomposition in \Cref{eq:block-preserving-decomposition}, with
$|U_j|=b$ and $|R|<B+b$.  Starting from a fixed
$h_0\in\phi^{-1}(q_0)$, set
\begin{equation*}
  h_j=\tau(h_{j-1},(U_j,g_j)),
  \qquad
  V_j=\pi_{h_{j-1},g_j}(U_j),
\end{equation*}
and define $f_{n,i}(u)=A_1V_1\cdots A_mV_mR$.  For fixed long blocks, this
map is a bijection: once the preceding seeds determine $h_{j-1}$, the $j$th
short block is transformed by a permutation.  By definition, it fixes every
long block and the tail.
Equation~\eqref{eq:controlled-block-projection} gives
\begin{equation*}
  \delta^*(q_0,f_{n,i}(u))
  =\delta^*(\phi(h_m),R).
\end{equation*}

It remains to check the circuit depth.  Each $T_{A_j}$ is computable by an
$i$-level product tree over the fixed monoid $M_{\mathcal A}$: a node
multiplies $O(\log n)$ monoid elements by an $\AC^0$ table lookup.
The aperiodicity above then makes all prefix hidden
states $h_j$ computable in $\AC^0$.  The blocks $V_j$, the copied positions,
and the final transition through $R$ are fixed lookups and another
$O(i)$-depth monoid product.  Thus both $f_{n,i}$ and $s_{n,i}$ are
computable in $\AC^0$.
\end{proof}

\Restate{theorem}{\cotuppertheorem}

\begin{proof}[Proof of \Cref{thm:cot-upper}]
Apply \Cref{lem:block-preserving-dfa-map} and use its decomposition
$u=A_1U_1\cdots A_mU_mR$.  The CoT positions store the short source blocks
$U_1,\ldots,U_m$.  In the visible output, the long blocks
$A_1,\ldots,A_m$ and the tail $R$ retain their source values, while the
lemma replaces each $U_j$ by $V_j$ and computes the final DFA state.  The
number of CoT positions is
\begin{equation*}
  O_L(m)
  =O_L\left(\frac{n}{(\log n)^i}\right).
\end{equation*}
Thus a two-round DLM samples the long blocks and tail into output positions
and the short source blocks into CoT positions in the first round.  In the
second round, it fills the replaced blocks and the label.  Since $f_{n,i}$
is an $\AC^0$-computable bijection, the visible word
is uniform and receives its correct label.  When $i=0$, the construction uses
$n$ CoT positions to store the source bits.
\end{proof}

\subsection{Round complexity of autoregressive models}
\label{app:arm-rounds}

An autoregressive model (ARM) is a DLM without revision whose policy
reveals the leftmost masked position in each round.  Its predictors satisfy
the same randomized-$\AC^0$ restriction as DLM predictors and read the
generated prefix.  For an output of length $\ell_n$ and $k_n$ CoT positions,
the number of rounds is $D_n=\ell_n+k_n$.  We define the round complexity
of an ARM family $S$ by
\begin{equation*}
  R_S(n)\coloneqq\max_{1\leq m\leq n}(\ell_m+k_m).
\end{equation*}
For a distribution family $\mathcal D$, define
$R^{\mathrm{ARM}}(\mathcal D)$ using the same $O$ and $\Omega$ conventions
as in \Cref{sec:resource-complexity}, ranging over ARM families that sample
$\mathcal D$ with any CoT budget.  Here the CoT budget may grow with $n$,
and each CoT position adds one round.  In particular, sampling
$\Pair_{L,n}$ requires at least $n+1$ rounds.

\begin{lemma}
\label{lem:arm-round-upper}
For every binary regular language $L$, there is an ARM family that samples
$\Pair_{L,n}$ using $n$ CoT positions in $2n+1$ rounds.
Consequently, $R^{\mathrm{ARM}}(\Pair_L)\in\Theta(n)$.
\end{lemma}

\begin{proof}
Let $G_n\colon\bits^n\to\bits^{n+1}$ be the $\AC^0$ map from the proof of
\Cref{thm:revision-upper}, so that $G_n(U)$ has law $\Pair_{L,n}$ for
$n$ independent fair bits $U$.  Use \Aref{alg:arm-pair-sampling}.

\begin{algorithm}[ht]
\caption{ARM sampling with $n$ CoT positions as a prefix}
\label{alg:arm-pair-sampling}
\begin{algorithmic}[1]
\State \textbf{Input:} length $n$
\State $z\gets\mask^{2n+1}$
\For{$i=1,\ldots,n$} \Comment{CoT prefix, one token per round}
  \State sample $z_i\sim\Unif(\bits)$ independently
\EndFor
\For{$j=1,\ldots,n+1$} \Comment{output, one token per round}
  \State $z_{n+j}\gets\bigl[G_n(z_1,\ldots,z_n)\bigr]_j$
\EndFor
\State \Return $(z_{n+1},\ldots,z_{2n+1})$
\end{algorithmic}
\end{algorithm}

Every prediction is a fair bit or an $\AC^0$ function of the generated
prefix, and the returned sequence has law $\Pair_{L,n}$.  The algorithm
uses $n$ CoT positions and $2n+1$ rounds, which together with the $n+1$
lower bound gives the claimed round complexity.
\end{proof}

\section{Approximate Conditional Sampling}
\label{app:approximate-uniform-sampling}

\subsection{TV and dyadic-rounding tools}

\begin{lemma}
\label{lem:tv-composition}
Let $\mu,\widetilde\mu$ be distributions on a finite set and let
$K_x,\widetilde K_x$ be conditional distributions.  Write $\mu\otimes K$
for the joint law obtained by drawing $x\sim\mu$ and then $y\sim K_x$.
Then
\begin{equation}
 d_{\TV}(\mu\otimes K,\widetilde\mu\otimes\widetilde K)
 \le d_{\TV}(\mu,\widetilde\mu)
   +\mathbb E_{x\sim\widetilde\mu}d_{\TV}(K_x,\widetilde K_x).
 \label{eq:tv-kernel-composition}
\end{equation}
Consequently, sequential conditional samplers with uniform local errors
$a_1,\ldots,a_m$ have joint error at most $\sum_i a_i$.  Independent
products satisfy
\begin{equation*}
 d_{\TV}\!\left(\bigotimes_i\mu_i,\bigotimes_i\nu_i\right)
 \le 1-\prod_i(1-d_{\TV}(\mu_i,\nu_i))
 \le\sum_i d_{\TV}(\mu_i,\nu_i).
\end{equation*}
Applying the same deterministic map cannot increase TV distance.  For an
event $G$ with $\mu(G)>0$, conditioning satisfies
$d_{\TV}(\mu,\mu(\cdot\mid G))=\mu(G^c)$.
\end{lemma}

\begin{proof}
Insert $\widetilde\mu\otimes K$ in the triangle inequality.  The first
joint distance equals $d_{\TV}(\mu,\widetilde\mu)$, and the second equals
the expectation in \Cref{eq:tv-kernel-composition}.  Iteration gives the
sequential bound.  Independent maximal couplings give the product bound.
Summing probabilities over fibers proves contraction under a deterministic
map, and expanding the TV sum proves the conditioning identity.
\end{proof}

\begin{lemma}
\label{lem:dyadic-tv-rounding}
Let $0<\eta\le1$.  A distribution on $M\ge1$ outcomes has a
support-preserving approximation with TV error at most $\eta$, generated by at most
$\lceil\log_2 M+\log_2(1/\eta)\rceil$ fair bits.  For hardwired outcomes
and probabilities, the sampler is in $\AC^0$, with size polynomial in
$M$, the seed length, and the output length.  Here support-preserving
means that the approximate law assigns no mass outside the original support.
\end{lemma}

\begin{proof}
For $m=\lceil\log_2 M+\log_2(1/\eta)\rceil$, largest-remainder rounding
gives integers $a_x\ge0$ with $\sum_xa_x=2^m$ and
$|a_x-2^m p_x|\le1$.  Start from $\lfloor2^mp_x\rfloor$ and distribute
the remaining units among the largest fractional remainders.  No unit
needs to be assigned to an outcome with $p_x=0$, so $a_x=0$ there.
The rounded law has TV error at most
$M/2^{m+1}\le\eta$.  Partition the $m$-bit integers into consecutive
intervals of lengths $a_x$.  Comparisons with hardwired endpoints and
selection of the corresponding output are computable in constant depth.
\end{proof}

\subsection{Two-round sampling with revision}
\label{app:approximate-revision-proof}

\begin{lemma}
\label{lem:subcritical-trajectory}
Let $\mathcal G$ be a finite deterministic binary labeled graph, possibly
with missing transitions, with a start state and an accepting set.  Suppose
every strongly connected component (SCC) with an internal cycle has
adjacency spectral radius less than $2$.  For every nonempty length-$n$ accepting slice and
$0<\epsilon\le1/2$, a support-preserving randomized-$\AC^0$ sampler
approximates its uniform law within TV error $\epsilon$ using
$n+O_{\mathcal G}(\log(1/\epsilon))$ fair bits.  Its size is
$\poly_{\mathcal G}(n,1/\epsilon)$ and its depth depends only on
$\mathcal G$.
\end{lemma}

\begin{proof}
An accepting trajectory has a unique category consisting of its SCC
itinerary, crossing edges, segment lengths, and final accepting state.
There are $(n+1)^{O_{\mathcal G}(1)}$ categories and at most
$|\mathcal G|$ segments per category.  Select a category with probability
proportional to its path count, rounded to TV error $\epsilon/4$ by
\Cref{lem:dyadic-tv-rounding}.  This costs
$O_{\mathcal G}(\log((n+1)/\epsilon))$ bits.  Given the category, its SCC
segments are independent uniform bridges between specified endpoints.

Consider a cyclic SCC adjacency matrix $\mathbf A$ with spectral radius $\lambda$,
period $d$, and positive left and right Perron vectors $\mathbf l,\mathbf r$,
normalized by $\mathbf l^\top\mathbf r=1$.
For compatible endpoints and lengths, periodic Perron--Frobenius convergence
gives
\begin{equation}
 (\mathbf A^b)_{uv}=d\lambda^b \mathbf r_u \mathbf l_v(1+e_b(u,v)),
 \qquad |e_b(u,v)|\le C\rho^{\lfloor b/d\rfloor},\quad \rho<1.
 \label{eq:subcritical-pf}
\end{equation}
To justify this periodic form, define the stochastic matrix
$\mathbf K(u,v)=\mathbf A(u,v)\mathbf r_v/(\lambda \mathbf r_u)$, whose stationary law is
$\pi(v)=\mathbf l_v\mathbf r_v$.  It has the same cyclic classes as $\mathbf A$, each with
stationary mass $1/d$.  On each class, $\mathbf K^d$ is irreducible and aperiodic.
The convergence theorem of \citet[Theorem~4.9]{levin2017markov} therefore
gives $\mathbf K^b(u,v)=d\pi(v)+O(\rho^{\lfloor b/d\rfloor})$ for compatible
endpoints.  Since $\pi$ is positive on this finite SCC and
$\mathbf A^b(u,v)=\lambda^b \mathbf r_u\mathbf K^b(u,v)/\mathbf r_v$, this implies
\Cref{eq:subcritical-pf} with a uniform relative error bound.

Choose $B\ge a\log_2((n+1)/\epsilon)$ to be a multiple of all SCC periods with
$B=a\log_2((n+1)/\epsilon)+O_{\mathcal G}(1)$, for a sufficiently large
constant $a$.  A segment of length at least $2B$ is split into blocks of
length $B$, with the last length in $[B,2B)$.  Shorter segments use one
block.  Singleton SCCs without a cycle have only zero-length segments.

For a long segment with endpoints $s,t$, the boundary tuple
$y=(y_1,\ldots,y_{k-1})$ has weight
\begin{equation*}
 (\mathbf A^B)_{s,y_1}\cdots(\mathbf A^B)_{y_{k-2},y_{k-1}}
 (\mathbf A^{b_k})_{y_{k-1},t}.
\end{equation*}
Substitution of \Cref{eq:subcritical-pf} makes the normalized leading term
a product with each boundary drawn from $\nu(v)=d \mathbf l_v\mathbf r_v$ on the cyclic
class of $s$.  This law is normalized because that class has stationary
mass $1/d$, and every intermediate boundary is in that class because
$B$ is a multiple of $d$.  With $\Delta=C\rho^{\lfloor B/d\rfloor}$, normalization
bounds the likelihood ratio by
$[((1-\Delta)/(1+\Delta))^k,((1+\Delta)/(1-\Delta))^k]$.
Its log magnitude is at most $4k\Delta$ when $\Delta\le1/2$.
Since the total number of blocks is $O_{\mathcal G}(n+1)$, choosing $a$
large enough makes the combined boundary-replacement error at most
$\epsilon/4$.  Increasing $B$ past the finite reachability threshold also
ensures that every selected boundary tuple admits compatible bridges.

Round every boundary law and every uniform conditional block law to TV
error $\delta=\epsilon/[C_0(n+1)]$, choosing $C_0$ so the total number
of each type of draw is at most $C_0(n+1)/4$.  All boundary draws run in
parallel, followed by all conditional block draws.  By
\Cref{lem:tv-composition}, category selection, boundary replacement,
boundary rounding, and block rounding contribute at most $\epsilon/4$
each.  Concatenation does not increase the resulting error.

It remains to count fair bits.  Choose $1<\gamma<2$ larger than every SCC
spectral radius.  The identity $\mathbf A^b\mathbf r=\lambda^b\mathbf r$ implies
\begin{equation*}
 N_{u,v,b}=(\mathbf A^b)_{uv}\le\lambda^b \mathbf r_u/\mathbf r_v
 \le C_{\mathcal G}\gamma^b.
\end{equation*}
Thus a length-$b$ block needs at most
\begin{equation}
 b\log_2\gamma+\log_2(1/\delta)+O_{\mathcal G}(1)
 \label{eq:subcritical-block-bits}
\end{equation}
fair bits.  \textbf{Since $\gamma<2$, the path-count contribution is fewer
than one fair bit per step.  This linear saving pays for boundary sampling
and approximation error.}

Put $h=\log_2\gamma<1$ and $t=\log_2((n+1)/\epsilon)$.
There are $O_{\mathcal G}(n/B+1)$ block and boundary draws.  Including
the category seed, \Cref{eq:subcritical-block-bits} gives
\begin{equation*}
 r\le hn+C_1\frac{nt}{B}+C_2t
 \le hn+\frac{C_1}{a}n+C_2t,
\end{equation*}
where $C_1,C_2$ can be chosen independently of $a$.  Indeed, each draw
has $O_{\mathcal G}(t)$ rounding and boundary overhead, and the sum of
the sampled block lengths is at most $n$.  Take
$C_1/a\le(1-h)/2$ and set $\kappa=(1-h)/2>0$.  Since
$C_2\log_2(n+1)-\kappa n$ is bounded above,
\begin{equation*}
 r\le(1-\kappa)n+C_2\log_2(n+1)+C_2\log_2(1/\epsilon)
 \le n+O_{\mathcal G}(\log(1/\epsilon)).
\end{equation*}
The category seed is independent of the remaining seed.  Within each
category, reserve disjoint slots using the maximum block budget over
its possible endpoints.  These budgets and output positions depend only
on the category and block lengths.  The remaining seed is shared across
category branches, so its budget is the maximum conditional budget.
Block lengths are below
$2B$, hence all bridge supports have polynomial size in $n,1/\epsilon$.
Category selection, parallel boundary sampling, parallel bridge sampling,
and output selection have constant total depth.
\end{proof}

\begin{lemma}
\label{thm:accepting-trajectory-sampler}
Let $\mathcal A=(Q,\bits,\delta,q_0,F)$ be a complete DFA for $L$,
and write $L_n=L\cap\bits^n$.  For every $n$ with $L_n\ne\varnothing$ and every
$0<\epsilon\le1/2$, a nonuniform randomized-$\AC^0$ circuit samples an
accepting trajectory within TV distance $\epsilon$ of the trajectory law
induced by $\Unif(L_n)$, using at most
\begin{equation}
 r_{n,\epsilon}\le n+C_L\log_2\frac1\epsilon
 \label{eq:accepting-seed-budget}
\end{equation}
fair bits.  Its size is $\poly_L(n,1/\epsilon)$ and its depth depends only
on the chosen DFA, as do all constants indexed by $L$.
\end{lemma}

\begin{proof}
Expand its states to $(q,a)\in Q\times\bits$, with transition
$(q,a)\mapsto(\delta(q,b),b)$ on symbol $b$, and add an initial copy of
$q_0$ with the corresponding transitions and acceptance status.
A trajectory now records its labels, and each step has two distinct
successors of probability $1/2$.  We use $Z_i$ for this expanded chain and
$\widehat F$ for its accepting states.  Its law conditioned on
$E_n=\{Z_n\in\widehat F\}$ is the trajectory law of $\Unif(L_n)$.

Let $\mathbf{A}_{\mathrm{bool}}$ be the Boolean adjacency matrix.  As in
\Cref{app:revision-proofs}, choose a constant $p$ with
$\mathbf{A}_{\mathrm{bool}}^p=\mathbf{A}_{\mathrm{bool}}^{2p}$.  In particular, $p$ is a
multiple of every SCC period.  For each residue $a\pmod p$, the limit
\begin{equation*}
 \alpha_a=\lim_{j\to\infty}\Pr(E_{jp+a})
\end{equation*}
exists.  It is positive precisely when an accepting trajectory of that
residue can enter a terminal SCC.  Indeed, terminal SCCs are closed,
transient-state probabilities decay exponentially, and within each terminal
cyclic class the chain converges exponentially to a positive stationary
law by applying \citet[Theorem~4.9]{levin2017markov} to the $p$-step
chain on each terminal cyclic class.  A positive accepting trajectory
ending in a terminal SCC can be extended by multiples of $p$ steps
back to its accepting endpoint with probability bounded away from zero.
It therefore gives a positive limiting contribution.
If $\alpha_a=0$, every accepting trajectory of that residue
avoids all terminal SCCs.

Suppose $\alpha_a>0$.  For all sufficiently large $n\equiv a\pmod p$,
$\Pr(E_n)\ge c_L>0$.  Let $\mathcal R$ be the union of terminal SCCs and
write
\begin{equation*}
 h_t(q)=\Pr_q(Z_t\in\widehat F).
\end{equation*}
Choose $T,R=O_L(\log(1/\epsilon))$ large enough for the estimates below,
and put $M=n-T-R$.  Bounded exceptional lengths and lengths $n<T+R$ are
handled by direct lookup on at most $2^n$ accepted words, using
\Cref{lem:dyadic-tv-rounding}.  In the latter case,
$n=O_L(\log(1/\epsilon))$, so $2^n=\poly_L(1/\epsilon)$.
This has polynomial size in $n,1/\epsilon$
and satisfies \Cref{eq:accepting-seed-budget}.

Set $G=\{Z_T\in\mathcal R\}$.  Finiteness gives constants $m\ge1$ and
$\eta>0$ such that, from every transient state, the chain reaches
$\mathcal R$ within $m$ steps with probability at least $\eta$.
Consequently $\Pr(G^c)\le(1-\eta)^{\lfloor T/m\rfloor}$, allowing us
to choose $T$ such that
\begin{equation}
 \Pr(G^c\mid E_n)
 \le\frac{\Pr(G^c)}{\Pr(E_n)}\le\epsilon/4.
 \label{eq:head-truncation}
\end{equation}
Thus replacing the target by its conditional law given $G$ costs at most
$\epsilon/4$.  For a length-$T$ head $v$ ending at $q(v)\in\mathcal R$,
its marginal under this restricted target is
\begin{equation*}
 \pi(v)=\frac{2^{-T}h_{M+R}(q(v))}{\Pr(E_n\cap G)}.
\end{equation*}
Only heads with positive numerator are used.

First consider the ideal construction that draws $v\sim\pi$, samples an
unconditioned length-$M$ trajectory from $q=q(v)$ using
\Cref{thm:dfa-run}, and then draws a uniform accepting length-$R$ tail
from its endpoint $s$.  For every resulting word $vwy$, its probability
relative to the restricted target is
\begin{equation}
 \frac{h_{M+R}(q)}{h_R(s)}.
 \label{eq:head-mid-tail-ratio}
\end{equation}
If $q$ is in cyclic class $i$ of a terminal SCC of period $d$, every
reachable middle endpoint $s$ is in class $i+M\pmod d$.  Both acceptance
probabilities therefore refer to the final class $i+M+R\pmod d$.
For that class, their common limiting acceptance probability is
$\beta=d\pi_{\mathrm{SCC}}(\widehat F\cap\text{final class})$, where $\pi_{\mathrm{SCC}}$ is the
stationary law on the SCC.  The positive head weight ensures $\beta>0$.
On every such compatible class,
periodic convergence gives
$h_t(u)=\beta(1+O_L(\rho^{\lfloor t/p\rfloor}))$ with $0<\rho<1$.
There are only finitely many classes.  We may therefore
choose $R=O_L(\log(1/\epsilon))$ so that every reachable $s$ has
$h_R(s)>0$ and \Cref{eq:head-mid-tail-ratio} lies in
$[1-\epsilon/4,1+\epsilon/4]$.  The ideal construction is within TV
distance $\epsilon/4$ of the restricted target.  The middle itself uses
$M$ fair bits and introduces no sampling error.

Apply \Cref{lem:dyadic-tv-rounding} to $\pi$ and, uniformly over $s$, to
the accepting tail law, giving each TV error $\epsilon/4$.  Both supports
have size at most $2^T$ or $2^R$.  By \Cref{lem:tv-composition}, the total
error is bounded by
\begin{equation*}
 \underbrace{\epsilon/4}_{\text{head restriction}}
 +\underbrace{\epsilon/4}_{\text{middle replacement}}
 +\underbrace{\epsilon/4}_{\text{head rounding}}
 +\underbrace{\epsilon/4}_{\text{tail rounding}}
 \le\epsilon.
\end{equation*}
The seed length is
\begin{equation*}
 [T+O_L(\log(1/\epsilon))]+M+[R+O_L(\log(1/\epsilon))]
 =n+O_L(\log(1/\epsilon)).
\end{equation*}
The short boundary lookups have polynomial size.  For each possible middle
start state, use the DFA-run circuit with the same middle seed and select
the appropriate output.  The three stages have constant total depth.

Suppose $\alpha_a=0$.  Delete the terminal SCCs.  This preserves all
accepting trajectories of the current residue and their weights $2^{-n}$.
The remaining transition matrix is substochastic.  We retain its edge
weights rather than normalizing rows, which would change relative path
probabilities.

For each cyclic SCC remaining after deleting terminal SCCs, let $\mathbf A$
be its internal adjacency matrix, $\lambda$ its Perron root, and $\mathbf l$
a positive left Perron vector.  The row sums of $\mathbf A$ are at most $2$,
with at least one strictly smaller.  Let $\mathbf1$ be the all-ones column
vector of the appropriate dimension.  Then
\begin{equation*}
 \lambda\mathbf l^\top\mathbf1=\mathbf l^\top\mathbf A\mathbf1<2\mathbf l^\top\mathbf1,
\end{equation*}
so $\lambda<2$.  \Cref{lem:subcritical-trajectory} applies and proves
\Cref{eq:accepting-seed-budget} for zero-density residues.

All lookup tables, length residues, and probability thresholds are
hardwired.  Projection to the labels preserves the error bound by
\Cref{lem:tv-composition}.
\end{proof}

\Restate{theorem}{\approximaterevisiontheorem}

\begin{proof}
By \Cref{thm:accepting-trajectory-sampler}, an $\AC^0$ map of at most
$n+C_L\log_2(1/\epsilon)$ fair bits samples an accepting trajectory with
TV error at most $\epsilon$. Projecting to its input symbols gives the
same error bound for $\Word_{L,n}$ by \Cref{lem:tv-composition}.
Use the $n$ output positions and $O_L(\log(1/\epsilon))$ CoT positions
to store the fair bits in round one, filling any unused positions with zeros.
In round two, evaluate this map and overwrite the output positions with
the sampled word. Leave the CoT positions unchanged. The policy distinguishes
the initial masked sequence from the filled sequence, and all deterministic
maps have size $\poly_L(n,1/\epsilon)$ and depth $O_L(1)$.
\end{proof}

\subsection{Round lower bound without revision}
\label{app:change-point-proof}

\begin{lemma}
\label{app:thm:change-point-lower}
Let $P_n=\Unif\{0^j1^{n-j}:0\le j\le n\}$.  The output distribution
$Q$ of any $D$-round no-revision sampler with $K$ CoT positions satisfies
\begin{equation}
 1-d_{\TV}(P_n,Q)\le\frac{2^K64^D}{\sqrt{n+1}}.
 \label{eq:change-point-tv-lower}
\end{equation}
Consequently, constant $K$ and TV error at most any constant $\epsilon<1$
require $\Omega_{K,\epsilon}(\log n)$ rounds, even with unrestricted
computation.
\end{lemma}

\begin{proof}
Define the affinity $\operatorname{Aff}(P,Q)=\sum_x\sqrt{P(x)Q(x)}$.
Since $\min\{P(x),Q(x)\}\le\sqrt{P(x)Q(x)}$, it suffices to bound
$\operatorname{Aff}(P_n,Q)$.

First, for every product distribution $q$ on $m$ bits,
\begin{equation}
 \sum_{j=0}^m\sqrt{q(0^j1^{m-j})}\le64.
 \label{eq:change-point-product}
\end{equation}
To see this, let $p_i=q(X_i=1)$.  Swapping an adjacent inversion
$p_i>p_{i+1}$ increases only the summand with cut at $i$ and leaves the
others unchanged.  We may assume $p_1\le\cdots\le p_m$.  Let $r$ be
the number of $p_i$ in $[1/4,3/4]$.  The $r+1$ cuts in or adjacent to
this interval each contribute at most $(\sqrt3/2)^r$.  Moving a cut outward
through either tail decreases its contribution by a factor at most
$1/\sqrt3$.  The sum is therefore at most
\begin{equation*}
 \frac{2}{1-1/\sqrt3}+(r+1)(\sqrt3/2)^r
 \le\frac{2}{1-1/\sqrt3}+\frac{1}{(1-\sqrt3/2)^2}<64.
\end{equation*}
Degenerate probabilities follow by continuity.

Next allow arbitrary history-dependent control and free deterministic
completion after the last round.  This only enlarges the sampler class.
Without CoT, we prove by induction that its affinity with a uniform target
on $s$ possible change points is at most $64^D/\sqrt s$.  For $D=0$,
a deterministic output has affinity at most $1/\sqrt s$.  In the first
round, the revealed positions have a product law $q$.  A legal revealed
pattern $0^j1^{m-j}$ leaves $s_j$ possible change points, uniformly
distributed, with $\sum_j s_j=s$.  Coordinates already determined by the
target can be supplied freely to the controller.  Conditional on each
legal pattern, induction and \Cref{eq:change-point-product} give
\begin{equation*}
 \operatorname{Aff}(P,Q)
 \le\sum_{j:s_j>0}\sqrt{\frac{s_j}{s}q(0^j1^{m-j})}
       \frac{64^{D-1}}{\sqrt{s_j}}
 \le\frac{64^D}{\sqrt s}.
\end{equation*}
Illegal patterns contribute zero.  The same argument covers a subset of
the available change points and any adaptive choice of positions.

Finally, let $X$ be the output word and $B$ the random string in the $K$ CoT
positions.  For $b\in\bits^K$, let $Q_b(x)=\Pr(X=x,B=b)$.
Force each CoT draw to its prescribed value in $b$, keeping the output
kernels unchanged, and denote the resulting output law by $\widehat Q_b$.
Any histories that cannot occur in the original sampler may be completed
arbitrarily.  A complete output and CoT assignment determines at most one
execution because the policy is deterministic and tokens are never
revised.  Forcing removes only CoT probability factors, each at most one,
so $Q_b(x)\le\widehat Q_b(x)$.  The forced process can be simulated by a
controller without CoT that knows $b$, hence
\begin{equation*}
 \operatorname{Aff}(P_n,Q)
 \le\sum_b\operatorname{Aff}(P_n,\widehat Q_b)
 \le\frac{2^K64^D}{\sqrt{n+1}}.
\end{equation*}
This proves \Cref{eq:change-point-tv-lower}.  In particular, TV error at
most $\epsilon$ implies
$6D+K\ge\tfrac12\log_2(n+1)+\log_2(1-\epsilon)$, proving
\Cref{thm:change-point-lower}.
\end{proof}

\Restate{theorem}{\changepointlowertheorem}

\begin{proof}
Apply \Cref{app:thm:change-point-lower} with $D=D_n$ and at most $K$ CoT
positions. TV error at most $\epsilon$ implies
$6D_n+K\ge\tfrac12\log_2(n+1)+\log_2(1-\epsilon)$.
For constant $K$ and $\epsilon<1$, this gives
$D_n=\Omega_{K,\epsilon}(\log n)$. The bound does not restrict the
computation performed by the policy or predictors.
\end{proof}

\section{Transformer Realization}
\label{app:transformer-realization}

\subsection{Circuit-to-Transformer implementation}

We adopt the finite-precision arithmetic of
\citet[Section~3.1]{li2024cot}, with ties rounded toward zero and overflow
saturated at the representable endpoints.  Iterated sums round after each
addition in the prescribed order.

For constant precision $s\geq2$, let $[\cdot]_s$ denote rounding to the nearest
element of $\mathcal F_s$, where
\begin{equation*}
  \mathcal F_s
  =\{j2^{-s}:j\in\mathbb Z,\ |j|\leq 2^{2s}-1\},
  \qquad
  B_s=\max\mathcal F_s=2^s-2^{-s},
  \qquad
  [\exp(-B_s)]_s=0.
\end{equation*}

\begin{lemma}
\label{lem:transformer-logits}
A map from a length-$N$ token sequence to the logits at all positions is
computable by a polynomial-width, constant-depth, constant-precision
Transformer with full attention if and only if the binary representations of
its logits are jointly $\AC^0$-computable.  For causal attention, the same equivalence
holds for logits that depend only on the available prefix.
\end{lemma}

\begin{proof}
The layerwise $\AC^0$ simulation of \citet[Theorem~3.1]{li2024cot}
also applies when attention sums range over all positions, and computes
the binary representations of all logits jointly.
For the converse, we adapt their circuit-to-Transformer construction.
One-hot positional encodings and a feed-forward layer place each token's
binary encoding in a disjoint value block.  Set every visible attention
score to $B_s$.  Since $[\exp(B_s)]_s=B_s$ and a rounded sum of copies of
$B_s$ equals $B_s$, every visible attention weight is $1$.
Full attention therefore gathers the entire input at every position,
while causal attention gathers the available prefix.

Retaining the destination's positional encoding lets a shared feed-forward
network select its output circuits and compute their logit digits in parallel.
For each logit, use the signed binary expansion
\begin{equation*}
  z=\sum_{k=-s}^{s-1}d_k2^k,
  \qquad d_k\in\{-1,0,1\},
\end{equation*}
with all nonzero digits having the sign of $z$.
These digits are $\AC^0$-computable from the logit's binary representation.
Store them in hidden coordinates and use output projection weights $2^k$.
Each partial sum lies in $\mathcal F_s$, so the projection recovers $z$
without rounding error or overflow.
The construction preserves constant depth and precision and polynomial width,
and adds no token positions or decoding rounds.
\end{proof}

\subsection{Transfer of the sampling bounds}

For a constant-sized vocabulary $\Sigma=\{v_1,\ldots,v_t\}$, token sampling
and unmasking are implemented by the following procedures.

\begin{algorithm}[ht]
\caption{Sampling with logits}
\label{alg:transformer-sampling}
\begin{algorithmic}[1]
\State \textbf{Input:} token logits $z_1,\ldots,z_t\in\mathcal F_s$
\ForAll{$j=1,\ldots,t$}
  \State $w_j\gets[\exp(z_j)]_s$
\EndFor
\State $W\gets[w_1+\cdots+w_t]_s$
\If{$W=0$}
  \State \Return token $v_1$
\EndIf
\ForAll{$j=1,\ldots,t$}
  \State $p_j\gets[w_j/W]_s$
\EndFor
\State sample $r$ uniformly from $\{0,1,\ldots,2^s-1\}$
\State $u\gets r/2^s$
\If{$u\geq\sum_{i=1}^t p_i$}
  \State \Return token $v_t$
\EndIf
\State $J\gets\min\{k\in[t]:u<\sum_{i=1}^k p_i\}$
\State \Return token $v_J$
\end{algorithmic}
\end{algorithm}

\begin{algorithm}[ht]
\caption{Unmasking with logits}
\label{alg:transformer-unmasking}
\begin{algorithmic}[1]
\State \textbf{Input:} policy logits
  $a_{\mathrm{keep}},a_{\mathrm{unmask}}\in\mathcal F_s$
\If{$a_{\mathrm{keep}}<a_{\mathrm{unmask}}$}
  \State \Return $\mathrm{unmask}$
\Else
  \State \Return $\mathrm{keep}$
\EndIf
\end{algorithmic}
\end{algorithm}

\Restate{theorem}{\transformerrealizationtheorem}

\begin{proof}[Proof of \Cref{thm:transformer-realization}]
\emph{Lower bounds.}
By \Cref{lem:transformer-logits}, Transformer logits are
$\AC^0$-computable.  At constant precision and vocabulary size,
\Aref{alg:transformer-sampling} and \Aref{alg:transformer-unmasking} use
constant-size computations and $O(1)$ fair bits per selected position.
Thus Transformer-realized families satisfy the circuit restrictions in
\Cref{sec:dlm-model}, so all lower bounds apply.

\emph{Upper bounds.}
It suffices to show that the logits implementing our constructions are
$\AC^0$-computable, then apply \Cref{lem:transformer-logits}.
For the vocabulary $\{\mask,0,1\}$, the distributions concentrated on $0$,
concentrated on $1$, and uniform on $\bits$ are realized by the respective
logit vectors
\begin{equation}
  (-B_s,0,-B_s),\qquad
  (-B_s,-B_s,0),\qquad
  (-B_s,0,0).
  \label{eq:transformer-logit-palette}
\end{equation}
For remasking, $(0,-B_s,-B_s)$ realizes the distribution concentrated on
$\mask$.  These claims follow from $[\exp(-B_s)]_s=0$.
All upper-bound constructions choose among these distributions in
$\AC^0$.  This includes the label marginal in \Cref{eq:label-marginal}
and the posterior of the last hidden bit, which is deterministic or uniform
on $\bits$ on every reachable state.  Their predictor logits are therefore
$\AC^0$-computable.  Their policies are also in $\AC^0$ and
are implemented by choosing between the logit pairs $(0,-B_s)$ and
$(-B_s,0)$.  Hence \Cref{lem:transformer-logits} realizes the same policies
and conditional distributions, preserving the round and CoT bounds and
the output law.

\emph{Causal attention for ARMs.}
In \Cref{lem:arm-round-upper}, all source bits appear in the CoT prefix,
and each subsequent prediction is an $\AC^0$ function of that prefix.
Thus the required logits depend only on already generated tokens, and the
causal version of \Cref{lem:transformer-logits} applies, preserving the
$n$ CoT positions and $2n+1$ rounds.  The $n+1$ round lower bound follows
because an ARM generates one token per round.
\end{proof}

\section{\texorpdfstring{Randomized-$\AC^0$ Sampling of Finite-State Distributions}{Randomized-AC0 Sampling of Finite-State Distributions}}
\label{app:ac0-sampling-results}

\subsection{Motivation}

Uniform sampling of accepted words supports model-based testing and Monte
Carlo model checking. \citet{basset2017uniform} study this task for networks
of automata, where choosing transitions uniformly can strongly bias the
distribution over complete executions. In their discussion of sampling in
$\mathsf{NC}^0$ and $\AC^0$, \citet[Section~1.1]{horacsek2026local} write
that ``it would be interesting to sample random walks on graphs
(equivalently, Markov chains)''.

Motivated by these questions, we obtain the following four
randomized-$\AC^0$ sampling results.
\begin{itemize}
  \item For every binary regular language $L$, the input--output pair
  distribution $\Pair_{L,n}$ can be sampled exactly using $n$ fair bits.
  \item For every binary regular language $L$ with
  $L\cap\bits^n\ne\varnothing$, the uniform distribution on
  $L\cap\bits^n$ can be sampled to TV error at most $\epsilon$ using at most
  $n+C_L\log_2(1/\epsilon)$ fair bits, with every output in that set.
  \item For every finite Markov chain $\mathcal M$, its complete trajectories
  can be sampled exactly if and only if every finite trajectory has dyadic
  probability. When exact sampling is possible, it uses
  $O_{\mathcal M}(n+1)$ fair bits.
  \item For every finite Markov chain $\mathcal M$ and set of states $F$ with
  $\Pr[X_n\in F]>0$, trajectories conditioned on $X_n\in F$ can be sampled
  to TV error at most $\epsilon$ using
  $O_{\mathcal M}(n+\log(1/\epsilon))$ fair bits. Every output is a
  positive-probability trajectory ending in $F$.
\end{itemize}

\subsection{Sampling distributions induced by regular languages}

\begin{theorem}[Exact sampling of input--output pairs]
\label{thm:pair-ac0-sampler}
For every binary regular language $L$, there is a polynomial-size
randomized-$\AC^0$ circuit family that samples $\Pair_{L,n}$ exactly.
\end{theorem}

\begin{proof}
Fix a DFA recognizing $L$.  By \Cref{thm:dfa-run}, a randomized-$\AC^0$
circuit samples its complete run on a uniform $X\sim\Unif(\bits^n)$ exactly.
Output $X$ together with the indicator that the final state is accepting.
This constant-depth postprocessing gives $\Pair_{L,n}$.
\end{proof}

\begin{theorem}[Approximate uniform sampling from regular languages]
\label{thm:uniform-regular-ac0-sampler}
For every binary regular language $L$, there is a nonuniform family
$(C_{n,\epsilon})$ of randomized-$\AC^0$ circuits such that, for every $n$
with $L\cap\bits^n\ne\varnothing$ and every $0<\epsilon\le1/2$, the output
distribution $Q_{n,\epsilon}$ of $C_{n,\epsilon}$ satisfies
\begin{equation*}
  d_{\TV}\!\left(Q_{n,\epsilon},\Word_{L,n}\right)\le\epsilon.
\end{equation*}
Each circuit uses at most $n+C_L\log_2(1/\epsilon)$ fair bits and has size
polynomial in $n$ and $1/\epsilon$.  Its depth depends only on $L$, and
$Q_{n,\epsilon}$ is supported on $L\cap\bits^n$.
\end{theorem}

\begin{proof}
Apply \Cref{thm:accepting-trajectory-sampler} to a complete DFA recognizing
$L$ and project each sampled accepting trajectory to its sequence of input
symbols.  This projection produces a distribution on $L\cap\bits^n$ and does
not increase total variation distance.
\end{proof}

\subsection{Exact sampling of Markov trajectories}

\begin{lemma}
\label{lem:chain-to-dfa}
For a finite Markov chain $\mathcal M=(Q,\mu,\mathbf P)$ with state set $Q$,
initial distribution $\mu$, and transition matrix $\mathbf P$, let
$\Path_n(\mathcal M)$ denote the law of $(X_0,\ldots,X_n)$, where
$X_0\sim\mu$ and $X_{i+1}$ is drawn from $\mathbf P(X_i,\cdot)$.
For a trajectory $\gamma=(x_0,\ldots,x_n)$, write
$p_{\mathcal M}(\gamma)\coloneqq\mu(x_0)\prod_{i=1}^n\mathbf P(x_{i-1},x_i)$.
Call $\mathcal M$ \textbf{path-dyadic} if every finite trajectory has
dyadic probability, and \textbf{transition-dyadic} if every entry
of $\mu$ and $\mathbf P$ is dyadic.  For every transition-dyadic chain
$\mathcal M$, there are a DFA
$\mathcal B=(Q_{\mathcal B},\bits,\delta_{\mathcal B},q_0,F)$, constants $v,s\ge1$, and a map $\phi:Q_{\mathcal B}\to Q$ such
that, for every $n$, the run $(X,y_0,y_1,\ldots,y_{v+sn})$ of $\mathcal B$
on a uniform $X\sim\Unif(\bits^{v+sn})$ satisfies
\begin{equation}
  \bigl(\phi(y_v),\phi(y_{v+s}),\ldots,\phi(y_{v+sn})\bigr)
  \overset{d}{=}
  \Path_n(\mathcal M).
  \label{eq:chain-to-dfa}
\end{equation}
\end{lemma}

\begin{proof}
Fix $s\ge1$ with $2^s\mathbf P(q,r)\in\mathbb Z$ for all $q,r$, and let
$\Lambda\coloneqq\bits^s$.  Build a DFA $\mathcal C=(Q,\Lambda,\delta_C,q_0,F)$ in
which exactly $2^s\mathbf P(q,r)$ letters move $q$ to $r$.  Then a uniform letter
moves $q$ to $r$ with probability $\mathbf P(q,r)$.  Fix $v\ge1$ with
$2^v\mu(q)\in\mathbb Z$ for all $q$, and a map $g:\bits^v\to Q$ such that
$|\{e:g(e)=q\}|=2^v\mu(q)$ for every $q$.

We encode $\mathcal C$ as a binary DFA by buffering blocks of $s$ bits.
Fix the binary tree of depth $v$ with $2^v$ leaves and edges labeled $0$ and
$1$.  Let $\mathcal B$ have states
\begin{equation*}
  Q_{\mathcal B}
  \coloneqq
  \bigl(\textstyle\bigcup_{j<v}\bits^j\bigr)
  \;\sqcup\;
  \bigl(Q\times\textstyle\bigcup_{j<s}\bits^j\bigr),
\end{equation*}
where a node at depth $j<v$ is named by the word $e\in\bits^j$ labeling its
path from the root, the $2^v$ leaves $e\in\bits^v$ are identified with the
states $(g(e),\varepsilon)$, and $\varepsilon$ denotes the empty buffer.  The
start state is the root.  The transition $\delta_{\mathcal B}$ moves down
the tree for the first $v$ steps.  From a buffer state $(q,w)$ with
$|w|<s-1$ it appends the input bit, and with $|w|=s-1$ it reads the last
bit, obtains a letter $u\in\Lambda$, and moves to
$(\delta_C(q,u),\varepsilon)$.  Set $\phi(q,\varepsilon)\coloneqq q$ and define
$\phi$ arbitrarily on the remaining states.

On a uniform word, the first $v$ bits select a leaf $e$ uniformly, so the
buffer state after $v$ steps is $(g(e),\varepsilon)$ with $g(e)\sim\mu$, and
each subsequent block of $s$ bits is then a uniform letter of $\Lambda$,
independent of the others.  Hence, at times $v,v+s,v+2s,\ldots$, the
states of $\mathcal B$ are $(Y_0,\varepsilon),(Y_1,\varepsilon),\ldots$ where
$(Y_j)$ is the chain of $\mathcal M$ started from $\mu$.  Applying $\phi$
gives \Cref{eq:chain-to-dfa}.
\end{proof}

\begin{lemma}
\label{thm:dyadic-projection}
Every path-dyadic Markov chain $\mathcal M=(Q,\mu,\mathbf P)$ is the projection of a
finite transition-dyadic chain
$\widetilde{\mathcal M}=(\widetilde Q,\widetilde\mu,\widetilde{\mathbf P})$: there is
a map $\phi:\widetilde Q\to Q$ such that, for every $n$,
\begin{equation}
  \bigl(\phi(\widetilde X_0),\ldots,\phi(\widetilde X_n)\bigr)
  \overset{d}{=}
  (X_0,\ldots,X_n),
  \label{eq:dyadic-projection}
\end{equation}
where $(\widetilde X_i)$ is the chain with initial distribution
$\widetilde\mu$ and transition matrix $\widetilde{\mathbf P}$, and $(X_i)$ is the
chain of $\mathcal M$.
\end{lemma}

\begin{proof}
Delete the states that are unreachable from the support of $\mu$.  This does
not change the trajectory law, and afterwards every state carries a positive
trajectory.  Every positive transition probability is then rational, since
$\mathbf P(q,r)=p_{\mathcal M}(\gamma r)/p_{\mathcal M}(\gamma)$ for any positive
trajectory $\gamma$ ending at $q$, since both trajectory probabilities
in this ratio are dyadic.

Fix an odd prime $p$ and, for a positive rational $a/b$ in lowest terms,
let $v_p(a/b)$ denote the exponent of $p$ in $a$ minus the exponent of $p$
in $b$.  Let $\mathcal G(r)$ be the set of positive trajectories ending at $r$,
and define
\begin{equation}
  \alpha_r^p
  \coloneqq
  \min_{\gamma\in\mathcal G(r)}
  v_p\bigl(p_{\mathcal M}(\gamma)\bigr)
  \ \ge\ 0,
  \label{eq:valuation}
\end{equation}
which is finite and attained, since $\mathcal G(r)$ is nonempty and $v_p$
is nonnegative on positive dyadic rationals.

Appending the edge $q\to r$ to a trajectory that attains $\alpha_q^p$ gives
\begin{equation}
  \alpha_r^p\ \le\ \alpha_q^p+v_p\bigl(\mathbf P(q,r)\bigr)
  \qquad\text{whenever } \mathbf P(q,r)>0.
  \label{eq:valuation-edge}
\end{equation}
The length-zero trajectory at $r$ gives
\begin{equation}
  \alpha_r^p\ \le\ v_p\bigl(\mu(r)\bigr)
  \qquad\text{whenever } \mu(r)>0.
  \label{eq:valuation-initial}
\end{equation}
Only finitely many odd primes occur in the numerators or denominators of
the positive entries of $\mu$ and $\mathbf P$.  Every positive trajectory
probability is a product of these entries, so $\alpha_q^p=0$ for every
other odd prime.  Hence
\begin{equation}
  w_q
  \coloneqq
  \prod_{p\ \mathrm{odd\ prime}} p^{\alpha_q^p}
  \label{eq:weights}
\end{equation}
is a finite positive integer for every $q$.  For every odd prime $p$,
\Cref{eq:valuation-edge} gives
$v_p\bigl(w_q\mathbf P(q,r)/w_r\bigr)=\alpha_q^p+v_p(\mathbf P(q,r))-\alpha_r^p\ge0$ when
$\mathbf P(q,r)>0$, and \Cref{eq:valuation-initial} gives
$v_p\bigl(\mu(q)/w_q\bigr)\ge0$ when $\mu(q)>0$.  Therefore,
\begin{equation}
  \frac{\mu(q)}{w_q}
  \quad\text{and}\quad
  \frac{w_q\mathbf P(q,r)}{w_r}
  \quad\text{are dyadic.}
  \label{eq:lift-weights}
\end{equation}

Now in $\widetilde{\mathcal M}$ each $q\in Q$ corresponds to $w_q$ states,
$\mathcal F_q\coloneqq\{(q,1),\ldots,(q,w_q)\}$.  Let
$\widetilde Q\coloneqq\bigsqcup_q\mathcal F_q$ and
$\phi(q,i)\coloneqq q$, and set $\widetilde\mu(q,i)\coloneqq\mu(q)/w_q$.
We construct $\widetilde{\mathbf P}$ so that
\begin{equation}
  \sum_{h'\in\widetilde Q}\widetilde{\mathbf P}(h,h')=1,
  \qquad
  \sum_{h\in \mathcal F_q}\widetilde{\mathbf P}(h,h')=\frac{w_q\mathbf P(q,r)}{w_r}
  \label{eq:lift-margins}
\end{equation}
for every $h\in\widetilde Q$, every $q,r\in Q$ and every $h'\in\mathcal F_r$.

Choose $\sigma$ such that
$m_{q,r}\coloneqq 2^{\sigma}w_q\mathbf P(q,r)/w_r$ is an integer for every $q,r$.
For each $q$ we need an integer matrix $\mathbf{C}^{(q)}$ with rows indexed by
$\mathcal F_q$ and columns by $\widetilde Q$, whose rows all sum to
$2^{\sigma}$ and whose column sums satisfy
$\sum_{h\in \mathcal F_q}\mathbf{C}^{(q)}(h,h')=m_{q,r}$ for every $h'\in \mathcal F_r$ and
$r\in Q$.  Both totals equal
$2^{\sigma}w_q$, since $\sum_r w_rm_{q,r}=2^{\sigma}w_q\sum_r\mathbf P(q,r)=
2^{\sigma}w_q$.  List each column label as many times as its required
column sum, and partition the resulting list into $w_q$ consecutive
groups of size $2^\sigma$.  The counts in each group form one row of
$\mathbf{C}^{(q)}$, giving the required nonnegative integer matrix.
For $h\in\mathcal F_q$, set
$\widetilde{\mathbf P}(h,h')\coloneqq \mathbf{C}^{(q)}(h,h')/2^\sigma$.

We claim by induction on $n$ that for every positive trajectory
$\gamma=(x_0,\ldots,x_n)$ and every $h\in \mathcal F_{x_n}$,
\begin{equation}
  \Pr\bigl[
    \phi(\widetilde X_0)=x_0,\ldots,
    \phi(\widetilde X_{n-1})=x_{n-1},
    \widetilde X_n=h
  \bigr]
  =
  \frac{p_{\mathcal M}(\gamma)}{w_{x_n}}.
  \label{eq:fiber-invariant}
\end{equation}
For $n=0$ this is the definition of $\widetilde\mu$.  For the step, let
$\gamma^-=(x_0,\ldots,x_{n-1})$, $q=x_{n-1}$, $r=x_n$, and
$h'\in \mathcal F_r$.  Summing
\Cref{eq:fiber-invariant} at level $n-1$ over $h\in \mathcal F_q$ and moving
one step,
\begin{equation}
  \Pr\bigl[\phi(\widetilde X_0)=x_0,\ldots,\widetilde X_n=h'\bigr]
  =
  \sum_{h\in \mathcal F_q}
  \frac{p_{\mathcal M}(\gamma^-)}{w_q}\,
  \widetilde{\mathbf P}(h,h')
  =
  \frac{p_{\mathcal M}(\gamma^-)\,\mathbf P(q,r)}{w_r}
  =\frac{p_{\mathcal M}(\gamma)}{w_r}.
\end{equation}
The second equality uses \Cref{eq:lift-margins}, and the last uses
$p_{\mathcal M}(\gamma)=p_{\mathcal M}(\gamma^-)\mathbf P(q,r)$.  This proves
\Cref{eq:fiber-invariant}.  Summing it over $h\in \mathcal F_{x_n}$ gives
$\Pr[\phi(\widetilde X_0)=x_0,\ldots,\phi(\widetilde X_n)=x_n]
=p_{\mathcal M}(x_0,\ldots,x_n)$ for every positive trajectory, and both
sides vanish for infeasible ones, which is \Cref{eq:dyadic-projection}.
\end{proof}

\begin{theorem}[Exact sampling of Markov trajectories]
\label{thm:markov-ac0-sampler}
Let $\mathcal M$ be a finite Markov chain.  The complete trajectory family
$(\Path_n(\mathcal M))_{n\ge0}$ admits an exact randomized-$\AC^0$
sampler family of size polynomial in $n+1$ if and only if every finite
trajectory of $\mathcal M$ has dyadic probability.  The depth bound is
independent of $n$.
\end{theorem}

\begin{proof}
For necessity, fix a length $n$ and let
$C_n:\bits^{r(n)}\to Q^{n+1}$ be an exact sampler for
$\Path_n(\mathcal M)$.  Each trajectory in its output receives one preimage
for every random string mapped to it, so its probability is an integer
multiple of $2^{-r(n)}$.  Exactness therefore forces every trajectory
probability to be dyadic.

For sufficiency, let $\mathcal M$ be path-dyadic.  By
\Cref{thm:dyadic-projection} it is the projection of a transition-dyadic
chain $\widetilde{\mathcal M}$ under a map $\phi$.  By
\Cref{lem:chain-to-dfa} there are a binary DFA $\mathcal B$ with start state
and constants $v,s$ such that the run of $\mathcal B$ on a uniform word of
length $v+sn$ projects, at times $v,v+s,\ldots,v+sn$, to
$\Path_n(\widetilde{\mathcal M})$.  By \Cref{thm:dfa-run}, $\mathcal B$ has
an exact randomized-$\AC^0$ sampler for its run using $v+sn$ fair bits and
polynomial size.  Reading off those positions and applying $\phi$ is a
constant-depth postprocessing, yielding an exact randomized-$\AC^0$ sampler
for $\Path_n(\mathcal M)$ of polynomial size.
\end{proof}

\subsection{Approximate sampling of acceptance-conditioned Markov trajectories}

\begin{theorem}[Approximate sampling of acceptance-conditioned Markov trajectories]
\label{thm:accept-conditioned-markov-ac0-sampler}
Let $\mathcal M=(Q,\mu,\mathbf P)$ be a finite Markov chain and $F\subseteq Q$.
For every $n\ge0$ with $\Pr[X_n\in F]>0$ and every
$0<\epsilon\le1/2$, there is a nonuniform randomized-$\AC^0$ sampler for
$\operatorname{Law}(X_0,\ldots,X_n\mid X_n\in F)$ with TV error at most
$\epsilon$. It uses $O_{\mathcal M}(n+\log(1/\epsilon))$ fair bits,
has size $\poly_{\mathcal M}(n+1,1/\epsilon)$ and depth depending only on
$\mathcal M$, and outputs only positive-probability trajectories ending
in $F$.
\end{theorem}

\begin{proof}
The SCC decomposition and block construction of
\Cref{lem:subcritical-trajectory} also apply to weighted trajectories.
Without the coefficient-one random-bit requirement, no subcriticality
assumption is needed.
We adapt the construction in \Cref{lem:subcritical-trajectory}, replacing
path counts by path probabilities. Decompose the support graph of $\mathbf P$
into SCCs. A category records the initial state, SCC itinerary, crossing
transitions, segment lengths, and final state in $F$. There are
$(n+1)^{O_{\mathcal M}(1)}$ categories. Select a category according to its
probability conditioned on $X_n\in F$, rounded to TV error $\epsilon/4$
using \Cref{lem:dyadic-tv-rounding}. These conditional probabilities are
hardwired, so no lower bound on $\Pr[X_n\in F]$ is required. Given the
category, the SCC segments are independent weighted bridges.

For a cyclic SCC, let $\mathbf W$ be the restriction of $\mathbf P$ to that SCC.
This irreducible nonnegative matrix may be substochastic. Let $\lambda>0$
be its Perron root, $d$ its period, and $\mathbf l,\mathbf r$ positive left
and right Perron vectors normalized by $\mathbf l^\top\mathbf r=1$. The stochastic matrix
$\mathbf K(u,v)=\mathbf W(u,v)\mathbf r_v/(\lambda\mathbf r_u)$ gives exactly the argument leading to
\Cref{eq:subcritical-pf}, now with $\mathbf W$ in place of $\mathbf A$. In particular,
for compatible endpoints and sufficiently large $b$,
\begin{equation*}
 (\mathbf W^b)_{uv}=d\lambda^b\mathbf r_u\mathbf l_v
 \bigl(1+O_{\mathcal M}(\rho^{\lfloor b/d\rfloor})\bigr),
 \qquad 0<\rho<1.
\end{equation*}
Choose $B=\Theta_{\mathcal M}(\log((n+1)/\epsilon))$ divisible by all
cyclic SCC periods and beyond their reachability thresholds. Split long
segments into blocks of lengths in $[B,2B)$, as in
\Cref{lem:subcritical-trajectory}. The exact boundary weight is a product
of entries of powers of $\mathbf W$. Substitution of the displayed estimate again
leaves the product law $\nu(v)=d\mathbf l_v\mathbf r_v$ on the appropriate cyclic class.
The same likelihood-ratio bound makes the total boundary-replacement
error at most $\epsilon/4$. Every boundary tuple in this product support
admits positive-weight bridges. Segments shorter than $2B$ use one block,
and acyclic singleton SCCs require no internal transitions.

Conditioned on the boundaries, a block from $u$ to $v$ of length $b$ has
path probabilities proportional to
$\prod_{j=1}^b \mathbf P(x_{j-1},x_j)$, with normalizer $(\mathbf W^b)_{uv}$.
Apply \Cref{lem:dyadic-tv-rounding} to the boundary laws and these weighted
block laws with local error $\delta=\epsilon/[C(n+1)]$, where
$C$ depends only on $\mathcal M$ and is large enough that each type of
rounding contributes at most $\epsilon/4$. Draw all boundaries in
parallel and then all blocks in parallel. By \Cref{lem:tv-composition},
the four error contributions sum to at most $\epsilon$. All rounding
preserves support, so every output is a positive-probability accepting
trajectory.

For the bit count, put $t=\log_2((n+1)/\epsilon)$. A length-$b$ block has
at most $|Q|^{b+1}$ possible state sequences and therefore uses
$O_{\mathcal M}(b+t)$ fair bits. Each boundary uses
$O_{\mathcal M}(t)$ bits, and there are
$O_{\mathcal M}(n/B+1)$ blocks and boundaries. Including the category seed,
the total is
\begin{equation*}
 O_{\mathcal M}\!\left(n+(n/B+1)t\right)
 =O_{\mathcal M}\!\left(n+\log(1/\epsilon)\right).
\end{equation*}
As in \Cref{lem:subcritical-trajectory}, category branches share the same
remaining random-bit slots, whose total budget is the maximum over
categories. Each block has length below $2B$, so its support is polynomial
in $n+1,1/\epsilon$. This also covers $B>n$, when whole segments are
sampled directly. Polynomially many category and endpoint branches,
constant-depth rounding circuits, and output multiplexers give the
claimed size and depth bounds. The case $n=0$ is a direct application of
\Cref{lem:dyadic-tv-rounding} to $\mu$ conditioned on $F$.
Taking $F=Q$ also gives approximate sampling of unconditioned trajectories.
\end{proof}

\end{document}